\documentclass[conference]{IEEEtran}
\IEEEoverridecommandlockouts
\usepackage{cite}
\usepackage{amsmath,amssymb,amsfonts}
\usepackage{algorithmic}
\usepackage{graphicx}
\usepackage{textcomp}
\usepackage{xcolor}
\usepackage{comment}
\usepackage{orcidlink}

\newcommand{\stitle}[1]{\vspace{0.7ex}\noindent\textbf{#1}}

\usepackage{xspace}

\usepackage{graphicx}
\usepackage{enumitem}
\usepackage{multirow}

\usepackage{subcaption}
\usepackage{colortbl}
\usepackage[table]{xcolor}   
\usepackage{caption}
\usepackage{colortbl}
\usepackage{xcolor}

\usepackage{booktabs}
\usepackage{tabularx}
\usepackage{graphicx}
\usepackage{makecell}

\usepackage{xcolor}
\usepackage{xparse}

\newif\ifshowrev
\showrevtrue        

\definecolor{RevZero}{RGB}{0,120,110} 
\definecolor{RevOne}{RGB}{180,30,30}     
\definecolor{RevTwo}{RGB}{140,90,40}     
\definecolor{RevThree}{RGB}{30,90,160}    
\newcommand{\revcolor}[1]{%
  \ifcase#1
    RevZero%
  \or RevOne%
  \or RevTwo%
  \or RevThree%
  \else black%
  \fi
}

\definecolor{good}{RGB}{198,239,206}   
\definecolor{fail1}{RGB}{255,220,220}  
\definecolor{fail2}{RGB}{255,150,150}  

\definecolor{good}{RGB}{198,239,206}   
\definecolor{fail1}{RGB}{255,220,220}  
\definecolor{fail2}{RGB}{255,150,150}  

\newcommand{\method}{PairedANNS\xspace}

\newcommand{\nikos}[1]{{\color{red} [nikos: #1]}}

\newcommand{\rev}[1]{#1}

\newcommand{\xiao}[1]{{\color{purple} [xiao: #1]}}

\newcommand{\samin}[1]{{\color{blue} [samin: #1]}}

\newcommand{\saminICDE}[1]{\textcolor{black}{#1}}

\newcommand{\saminsigmodref}[1]{#1}

\def\BibTeX{{\rm B\kern-.05em{\sc i\kern-.025em b}\kern-.08em
    T\kern-.1667em\lower.7ex\hbox{E}\kern-.125emX}}
\begin{document}

\title{Beyond Standalone Indexes: A Pairing Paradigm for Approximate Nearest Neighbor Search
}


\author{
\IEEEauthorblockN{
Ahmed Samin Yeaser Kabir\orcidlink{0000-0003-4770-7487}\textsuperscript{1},
Xiao Luo\orcidlink{0009-0001-3414-2168}\textsuperscript{1},
Dimitris Dimitropoulos\orcidlink{0009-0005-1874-829X}\textsuperscript{2},
Nikos Mamoulis\orcidlink{0000-0003-3423-4895}\textsuperscript{2},
John Paparrizos\orcidlink{0000-0002-7592-748X}\textsuperscript{1,3}
}

\IEEEauthorblockA{
\textsuperscript{1}The Ohio State University
\quad
\textsuperscript{2}University of Ioannina \& Archimedes
\quad
\textsuperscript{3}Aristotle University of Thessaloniki
}

\IEEEauthorblockA{
\{kabir.36, luo.1632\}@osu.edu,
\{ddimitropoulos, nikos\}@cs.uoi.gr,
john@paparrizos.org
}
}

\maketitle

\begin{abstract}
Similarity search is a core database operation, and large-scale deployments rely 
on approximate nearest neighbor search (ANNS) methods from four main families: graph, 
quantization, hashing, and tree methods. Each family offers distinct recall--search--construction trade-offs. Prior evaluations provide limited insight into how the results of different ANNS methods relate, or how stable they remain across datasets and parameter choices.
Motivated by these gaps, we conduct an empirical study of representative ANNS methods on 20 real-world datasets that reveals substantial behavioral differences between methods and complementarity between their results. Guided by these observations, we investigate the effectiveness of combining ANNS results from different methods, and systematically compare the performance of ANNS index pairings against standalone methods. We demonstrate that index pairings attain accuracy comparable to, and often exceeding, that of tuned standalone indices under identical search and construction latency budgets, limiting the need for per-dataset parameter tuning.
\saminICDE{Furthermore, we demonstrate that shared vector storage substantially reduces storage overhead and improves query efficiency, with limited impact on construction time.}
\end{abstract}


\section{Introduction}

\looseness=-1
Similarity search—the task of finding vectors most relevant to a query—serves as a core primitive in AI and modern database systems~\cite{yang2020pase,postgre,2021milvus,tcolud,mongdb}, supporting applications such as content-based information retrieval~\cite{JangKFP11,LI2021675}, retrieval-augmented generation~\cite{10.5555/3495724.3496517,huang2024surveyretrievalaugmentedtextgeneration,10707868} and recommender systems~\cite{10.1145/3340631.3394870,10.1145/371920.372071}. \textit{Exact nearest neighbor search} returns the $k$ closest vectors under a chosen similarity metric, but its cost grows rapidly with dataset size and dimensionality. To scale to modern workloads, \textit{approximate nearest neighbor search (ANNS)} methods~\cite{DBLP:journals/pami/JegouDS11,
DBLP:journals/pvldb/FuXWC19,DBLP:journals/pami/MalkovY20,10.14778/2850469.2850470,dstree} relax this guarantee and 
retrieve $k$ vectors that are near the query, but not necessarily the exact $k$ nearest neighbors, offering substantial improvements in latency and memory efficiency with minimal impact on recall.

\looseness=-1
ANNS methods span four major categories: hashing, quantization, graph, and tree methods.
Specifically, 
\textit{hashing} methods \cite{10.14778/2850469.2850470,9101374,pmlr-v97-lei19a,10184454,10.14778/3377369.3377374,10.1145/3318464.3389778} map similar vectors to nearby hash values for fast candidate selection.
\textit{Quantization} methods \cite{DBLP:journals/pami/JegouDS11,DBLP:conf/cvpr/GeHK013,9835314,10.14778/2856318.2856324,DBLP:conf/kdd/BlalockG17,6296665} compress vectors into compact codes that approximate distances while reducing memory consumption.
\textit{Graph} methods \cite{DBLP:journals/corr/FuC16,DBLP:journals/corr/abs-1810-07355,
DBLP:journals/pvldb/FuXWC19,
8681160,10.1016/j.patcog.2019.106970,DBLP:journals/pami/MalkovY20,subramanya2019diskann} build navigable neighborhood structures and guide search toward high-recall regions through local connectivity.
\textit{Tree} methods \cite{muja_flann_2009,spotify_annoy,scannDBLP:conf/icml/GuoSLGSCK20} partition the vector space into hierarchical regions and examine promising subtrees during query processing.
Each category offers distinct strengths: hashing offers fast construction, quantization enables fast distance computation, graph methods provide high recall, and trees work well on low-dimensional data.

{
\setlength{\abovecaptionskip}{0pt}
\begin{figure}[t]
    \centering
    \includegraphics[width=0.99\linewidth]{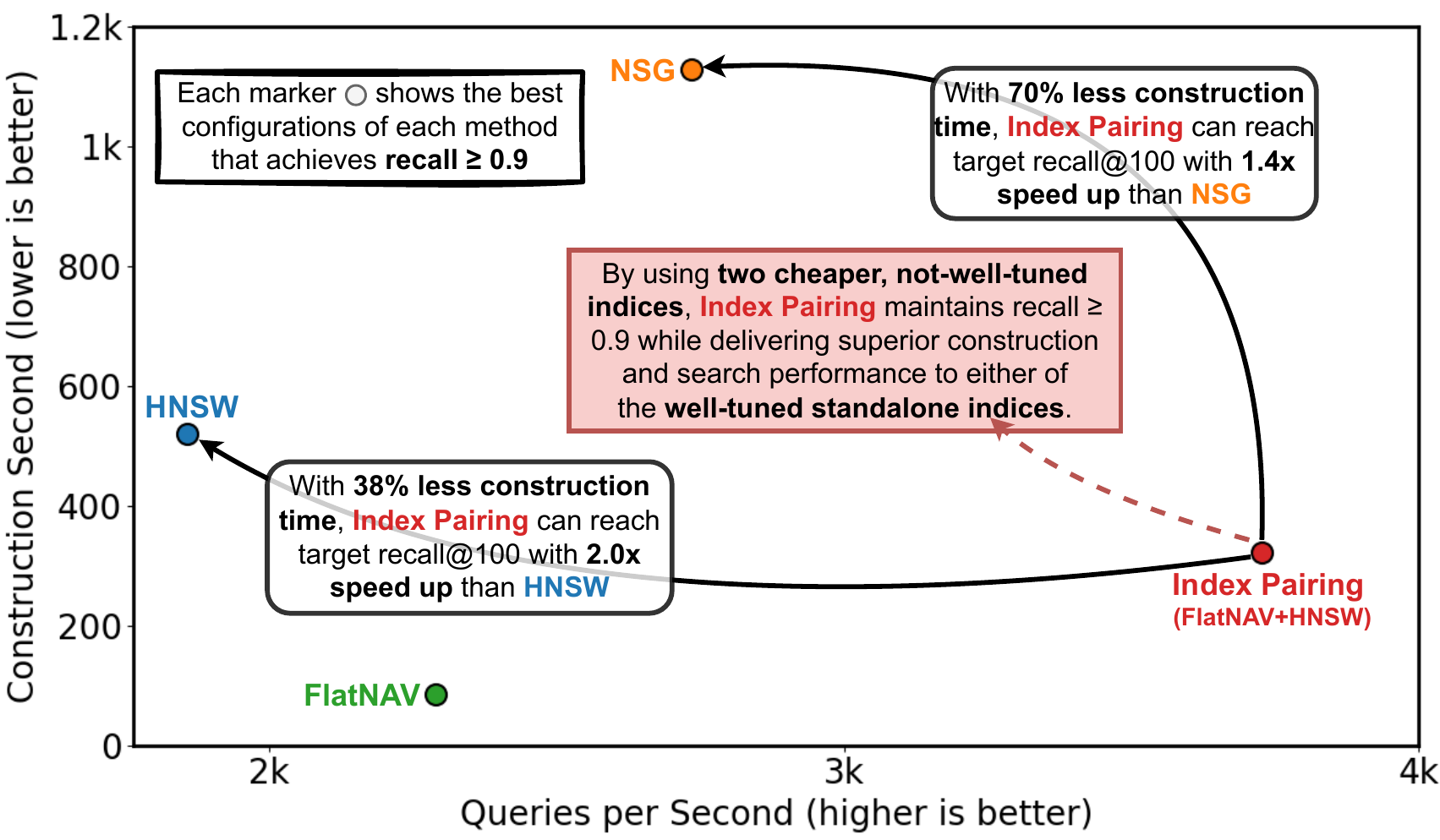}
    \caption{Results on the SIFT~\cite{DBLP:journals/pami/JegouDS11} dataset highlighting that index pairing—running two independent graph indices and merging their results—achieves superior performance among configurations meeting the recall $\ge$ 0.9 target.}
    \label{fig:introduction}
\end{figure}
}

\stitle{Trade-offs in ANNS methods.}
\looseness=-1
Despite decades of progress, the trade-offs across ANNS categories remain underexplored: prior evaluation studies~\cite{AUMULLER2020101374,jaasaari2025vibe} often emphasize only a subset of performance dimensions, creating the impression that certain categories dominate the area. 
We begin by \rev{
confirming previous studies 
\cite{AUMULLER2020101374,8681160,10.14778/3368289.3368303,10.14778/3476249.3476255,10.1145/3709693}, showing that no \emph{universally dominant} ANNS methods exist}—i.e., methods that consistently perform best within or across categories under all criteria. 
We show that, even within the same category, no clear champion emerges once all performance factors are considered; e.g., a method that leads in throughput may fall behind in  construction cost. These findings highlight the challenges practitioners face when selecting ANNS methods: without a universally strong method, they must rely on costly trial-and-error to tune parameters, test multiple indices, and balance throughput, accuracy, and construction time for their specific workloads~\cite{zhong2025vsag}.

\stitle{Variability, stability, and complementarity of ANNS methods.}
\looseness=-1
Most existing evaluations focus primarily on aggregate trade-offs between accuracy, search latency, and construction time, offering limited insight into the underlying behaviors of ANNS methods. This leaves important questions unanswered—such as \emph{why} different methods behave differently, how their retrieved neighbor sets relate to one another, and how stable their performance is under varying parameters or across datasets.
To address this gap, we investigate several additional characteristics of ANNS methods.
\rev{First, we examine the \emph{complementarity} of retrieved true neighbors across methods.}
Our analysis shows that inter-family combinations share \rev{41\%--59\%} of their returned true neighbors, while graph-based methods share \rev{69\%--73\%} on average, highlighting the inherently different search behaviors of these techniques.
\saminICDE{\saminICDE{Second, we investigate the \emph{transferability} of tuned configurations across datasets and find that ANNS methods often fail to maintain their target recall as data characteristics change. For instance, HNSW configurations optimized on one dataset fail to achieve their target recall in 22 out of 27 combinations across nine other datasets and three configurations, highlighting the need for dataset-specific parameter tuning.}}
Third, we investigate how the strengths of different ANNS methods vary across objectives such as construction cost, search latency, and accuracy, and again observe complementarity: methods that are fast to construct tend to be slower at query time when targeting a fixed recall level.

\stitle{Pairing ANNS methods.}
Motivated by these observations, we propose a new ANNS paradigm that pairs two independent indices and merges their $k$NN results, rather than relying on a single finely tuned index.
Because the indices retrieve different neighbors, their merged results can outperform either index alone.
To systematically assess pairing effectiveness, we employ a \textit{multi-constrained objective function} that jointly evaluates recall under query-latency and construction-cost budgets, unifying trade-offs previously examined in isolation.
In the second part of this paper, we experimentally explore the effectiveness of this idea. Our first set of experiments examines whether combining the results of two methods from the same category (e.g., two graph indices) or from different categories (e.g., one graph and one quantization index) can outperform tuned standalone ANNS methods. 
Second, motivated by the tedious nature of tuning individual ANNS indices~\cite{zhong2025vsag} and the weak transferability of well-tuned parameters across datasets, we ask whether a well-tuned index can be matched or even surpassed by a pairing of untuned complementary indices.

Our evaluation answers both questions largely in the affirmative.
As illustrated in Figure~\ref{fig:introduction}, pairing two graph indices on the SIFT dataset can deliver over $1.4\times$ higher throughput with less than $38\%$ of the construction time of tuned standalone indices at the recall $\ge$ 0.9 target.
\saminICDE{We further investigate the storage overhead of index pairing and demonstrate that shared vector storage reduces memory requirements to 0.74$\times$ and 0.56$\times$ those of separate storage for HNSW–NSG and FLATNAV–NSG, respectively, while improving query throughput by 15–83\%. Notably, shared storage reduces construction time by 8\% for FLATNAV–NSG, with only an 11\% increase for HNSW–NSG.}
Although pairings do not always outperform single indices,  
they often achieve superior performance without the need for tedious tuning. \rev{\textit{Our experimental study lays the groundwork for understanding when and why 
pairing yields improvements, enabling future systems to effectively design, select, and learn pairing strategies that exploit the complementarity of  ANNS methods.}}

\stitle{Outline and Contributions.}
\looseness=-1
We start by providing the necessary background (Section ~\ref{sec:related}), outline research questions that shape our study (Section ~\ref{sec:motivation}), and introduce our experimental settings (Section ~\ref{sec:exp_setting}).
Then, we make the following contributions:
  \begin{itemize}[noitemsep,topsep=2pt,parsep=0pt,partopsep=0pt,leftmargin=0.5cm]
    \item We validate that no single ANNS method consistently outperform others across all datasets and performance axes, including recall, query latency, and construction cost (Section~\ref{sec:no_method_win_all}).

    \item We assess nearest-neighbor complementarity across ANNS methods and hyperparameter transferability across datasets (Sections \ref{sec:complementary} and \ref{sec:hyperparam-generalization}).

    \item We characterize the diverse behaviors of ANNS methods across recall, query latency, and construction cost, and determine when two indices work well together as a pairing (Section~\ref{sec:complementary_strength}).

    \item We introduce \method, a novel ANNS index pairing paradigm that provides a unified framework for constructing, executing, and integrating multi-index search strategies (Section~\ref{sec:paired_anns}).

    \item We formulate a multi-constrained objective function to jointly evaluate recall, query latency, and construction cost. \rev{Using this objective function, we compare ANNS pairings with standalone methods across datasets and execution modes (Section~\ref{sec:eval:pairings}).}
    \item We evaluate how \method reduces the need for per-dataset parameter tuning by comparing its performance against 
    well-tuned standalone indices (Section~\ref{sec:no_tune}).
    \item \saminICDE{We investigate the storage overhead of index pairing and demonstrate how shared vector storage reduces memory requirements while maintaining competitive query performance and construction costs (Section~\ref{sec:same:storage}).}
        
  \end{itemize}

Finally, we summarize our key findings (Section~\ref{sec:summary}), provide guidelines for applying PairedANNS (Section~\ref{sec:guideline}), discuss future research directions (Section~\ref{sec:future-work}), and conclude the paper (Section~\ref{sec:conclusion}).
\section{Background and Related Work}\label{sec:related}

Section \ref{sec:related:def} reviews the problem of similarity search.
Then, we briefly overview the four primary categories of ANNS methods:  \emph{hashing-based}, \emph{quantization-based}, \emph{graph-based}, and \emph{tree-based} (Section \ref{sec:related:methods}).
Other related work is discussed in Section \ref{sec:relted:other}.

\subsection{Exact and Approximate Similarity Search}
\label{sec:related:def}

Similarity search retrieves the most similar items to a given query from a database. 
Formally, given a dataset of $n$ real-valued $d$-dimensional vectors 
$\mathbf{X} = \{\mathbf{x}_1, \dots, \mathbf{x}_n\} \subset \mathbb{R}^d$ 
and a query vector $\mathbf{q} \in \mathbb{R}^d$, the objective is to find:
\[
\text{NN}(\mathbf{q}) = \arg \min_{\mathbf{x} \in \mathbf{X}} \text{dist}(\mathbf{q}, \mathbf{x}),
\]
where $\text{dist}(\mathbf{q},\mathbf{x})$ denotes the distance between vectors $\mathbf{q}$ and $\mathbf{x}$. 
Although distance functions vary by application, Euclidean distance is widely used in practice \cite{8681160,DBLP:journals/pami/WangZSSS18}, so we adopt it in this analysis. NN search naturally generalizes to $k$NN search, where the goal is to retrieve the $k$ nearest neighbors.

\saminICDE{Similarity search methods are classified as \textit{exact} or \textit{approximate} \cite{DBLP:journals/pieee/WangLKC16,DBLP:journals/pami/WangZSSS18}. While exact methods guarantee true nearest neighbors, they often fail to meet real-time requirements. Approximate methods trade some accuracy for efficiency, enabling real-time search over large-scale, high-dimensional datasets \cite{10.14778/3368289.3368303,8681160,DBLP:journals/pieee/WangLKC16}. Balancing accuracy and efficiency remains a central challenge in ANNS design \cite{DBLP:conf/sisap/AumullerBF17}.}

\subsection{ANNS Method Categories}
\label{sec:related:methods}

\subsubsection{Hash-Based Methods}

Locality-Sensitive Hashing ({\bf LSH}) \cite{10.5555/645925.671516,10.1145/276698.276876} was the first ANNS  method. LSH employs specialized hash functions to project high-dimensional data into compact, lower-dimensional representations. Such functions utilize random projection vectors to map input data to scalar values and assign them to specific hash buckets. 
By design, similar data points are likely to fall into the same bucket.
LSH uses multiple hash functions to retrieve candidates from independent hash tables, which are aggregated and re-ranked using exact distances.
{\bf C2LSH} \cite{10.1145/2213836.2213898} reduces LSH memory usage through collision counting and virtual rehashing, though the latter introduces notable computational overhead. \textbf{QALSH} \cite{10.14778/2850469.2850470} addresses this limitation by query-aware bucket partitioning and indexing base vectors with a B$^+$-tree, enabling virtual hash tables to be generated on demand during queries.
\textbf{PM-LSH} \cite{10.14778/3377369.3377374} integrates the strengths of range-expansion and multi-indexing paradigms to address their shortcomings. 
\textbf{DB-LSH} \cite{10184454} uses query-based dynamic bucketing, replacing fixed-width hash buckets with multi-dimensional indices. 


\subsubsection{Quantization-based methods}
Unlike hash-based approaches, quantization-based ANNS methods are data-dependent. They compress vectors using learned codebooks, typically comprising $K$ centroids obtained via \textit{k}-means clustering.
Each vector is then approximated by the index of its nearest centroid, enabling compact storage and fast approximate distance computation through lookup tables.
Product Quantization (PQ) \cite{DBLP:journals/pami/JegouDS11} partitions vectors into disjoint subspaces and encodes them using learned codeword indices, reducing storage and computation costs. \textbf{IVFPQ} \cite{DBLP:journals/pami/JegouDS11} combines coarse clustering with PQ within each partition. \textbf{Optimized Product Quantization (OPQ)} \cite{DBLP:conf/cvpr/GeHK013} reduces quantization distortion through a learned rotation but retains uniform bit allocation. \textbf{Variance-Aware Quantization (VAQ)} \cite{9835314} addresses this limitation through variance-proportional bit allocation. \textbf{RaBitQ} \cite{10.1145/3654970} enables fast bitwise distance estimation using few bits per dimension with theoretical guarantees.

Hardware-aware optimizations further accelerate quantization-based ANNS. PQ leverages cache-resident lookup tables, while \textbf{PQFS} \cite{10.14778/2856318.2856324} compresses these tables to fit within SIMD registers, enabling vectorized distance computations. \textbf{Bolt} \cite{DBLP:conf/kdd/BlalockG17} and \textbf{QuickADC} \cite{andre2017quickadc} apply similar principles by using smaller codebooks and approximate distance matrices to further reduce computational overhead. 


\subsubsection{Graph-Based Methods}
Graph-based methods 
represent data points as nodes in a navigable graph, where queries iteratively traverse from a seed node toward closer neighbors until no improvement is found.
\textbf{HNSW} \cite{DBLP:journals/pami/MalkovY20}, inspired by probabilistic skip lists \cite{10.1145/78973.78977}, organizes sparse long-range links above dense local neighborhoods, enabling coarse-to-fine graph traversal.
\textbf{NGT} \cite{DBLP:journals/corr/abs-1810-07355} introduced a three-level degree-adjustment mechanism that carefully balances indegrees and outdegrees, producing more stable and efficient graph topologies than earlier constructions. 
\textbf{NSG} \cite{DBLP:journals/pvldb/FuXWC19}, based on the Monotonic Relative Neighborhood Graph \cite{Dearholt1988MonotonicSN}, ensures connectivity and controls node degrees to shorten search paths and accelerate traversal.
Most recently, \textbf{FLATNAV} \cite{DBLP:journals/corr/abs-2412-01940} leverages natural hubs in high-dimensional spaces to match HNSW’s performance using a single-layer graph.
In a different direction, \textbf{DISKANN} \cite{subramanya2019diskann,DBLP:journals/corr/abs-2105-09613,10.1145/3543507.3583552} scales ANNS to billion-point datasets by storing the index on SSDs and partitioning the data into compact, search-optimized chunks. In contrast, \textbf{RoarGraph} \cite{10.14778/3681954.3681959} constructs an efficient OOD-ANNS graph by directly leveraging the query distribution, allowing the index to better align with out-of-distribution query patterns.

Beyond standard graph structures, several methods blend graph navigation with quantization to reduce memory and accelerate distance evaluation. \textbf{SVS} \cite{10.14778/3611479.3611537} enhances DISKANN by combining locally adaptive vector quantization with advanced prefetching, substantially lowering memory usage and random-access overhead. 
\textbf{LeanVec} \cite{tepper2024leanvecsearchingvectorsfaster} introduces dimensionality-reduction techniques for both in-distribution and out-of-distribution queries. \textbf{GLASS} \cite{PyGlass} incorporates scelar quantization directly into graph based methods such as HNSW and NSG. \textbf{NGT-QG} \cite{DBLP:journals/corr/abs-1810-07355} integrates product quantization into graph-based indexing by storing compact PQ codes for each vertex and its neighbors. \textbf{SymphonyQG} \cite{10.1145/3709730} improves upon NGT-QG and aligns it tightly with FastScan, refining the structure to achieve a more seamless quantization–graph integration.

\subsubsection{Tree-based methods}
\saminICDE{Tree-based methods hierarchically partition the data space.} \textbf{KD-tree}~\cite{DBLP:journals/cacm/Bentley75} is a binary tree that recursively partitions multidimensional data along alternating dimensions. Nearest-neighbor search prioritizes branches closer to the query.
\textbf{ANNOY}~\cite{spotify_annoy} addresses the limitations of high-dimensional tree search by building multiple random-hyperplane partition trees and aggregating their query results.
\textbf{SCANN} \cite{Sun2020_ScaNN} is a hybrid method that partitions the space using learned clustering and applies quantization within each partition. \textbf{SPTAG} \cite{ChenW18} unifies tree partitioning
with graph refinement based on relative neighborhood graphs \cite{WangWJLZZH14,ChenW18,ChenW21}.

\subsubsection{Comparative Overview of ANNS Categories}
Prior experimental studies~\cite{AUMULLER2020101374,8681160,10.14778/3368289.3368303,10.14778/3476249.3476255,10.1145/3709693} show that no ANNS category consistently dominates across performance metrics. Graph-based methods generally offer superior accuracy–latency trade-offs, quantization methods prioritize memory efficiency, and hash-based methods enable fast construction, often at the expense of recall. Even within the same family, construction and query efficiency rankings differ, revealing inherent trade-offs. Building on these findings, we investigate whether such trade-offs reflect structural complementarity across ANNS methods. Our results suggest that these methods are not merely competing alternatives but complementary approaches with distinct strengths.


\subsection{Other Related Work}\label{sec:relted:other}
Filtered ANN Search ~\cite{chronis2025filtered} extends vector search by integrating attribute-level predicates directly into the retrieval pipeline—a direction orthogonal to the index-pairing strategy examined in this work. Prior research in filtered ANNS follows two primary trajectories. The first targets discrete attributes, supporting equality-based predicates through separate per-value indices or inverted lists~\cite{10.1145/3543507.3583552,HQANN,nhq,patel2024acorn,li2025sieve,yin2025deg}. The second addresses continuous attributes by embedding numeric range constraints into the search process using multi-dimensional partitioning, attribute-aware quantization, or metadata-guided pruning~\cite{rangepq,jiang2025digra,liang2024unify,eslami2024memento,xu2024irangegraph}. Collectively, these techniques allow ANN systems to enforce both similarity and attribute filters within a unified retrieval framework.

Multi-objective optimization is essential in systems with competing performance goals. MnasNet~\cite{DBLP:conf/cvpr/TanCPVSHL19} and NetAdapt~\cite{Yang_2018_ECCV} balance accuracy and hardware latency, while RankFlow~\cite{10.1145/3477495.3532050} trades off ranking quality and retrieval efficiency. The Greedy Miser~\cite{10.5555/3042573.3042740} optimizes prediction accuracy under test-time budgets, whereas AdaEdge~\cite{10597763} adaptively selects compression strategies under storage, throughput, and accuracy constraints. These studies highlight the importance of balancing competing objectives across computational systems.

\section{Research Questions (RQs)} \label{sec:motivation}

\stitle{Trade-offs and complementarity of ANNS Methods.}

\noindent{\em \textbf{RQ1.} Does any single method consistently outperform others within or across categories?} 

\saminICDE{We evaluate ANNS methods in terms of accuracy, QPS, and construction cost. As their performance varies across conditions, we investigate their complementarity in recovering true nearest neighbors, motivating our second research question:}

\noindent{\em \textbf{RQ2.} To what extent are the ANN results of the various methods different and complementary to each other?}

Practical deployment also depends on the {\em stability} of tuned configurations across datasets. Poor cross-dataset performance makes reliance on a single configuration fragile, motivating our investigation of hyperparameter {\em transferability}.

\noindent{\em \textbf{RQ3.} To what extent are hyperparameters  specific to a dataset  effective when used on other datasets?}

The relative performance of ANNS methods can vary significantly across accuracy, construction time, and query latency. We therefore investigate whether different methods exhibit complementary strengths;
for example, fast-to-construct methods may underperform in terms of query throughput.

\noindent{\em \textbf{RQ4.} When do two ANNS methods exhibit complementary strengths across different performance objectives?}

\saminICDE{Understanding these complementary strengths guides method pairing to improve ANNS performance.}

\stitle{Pairing ANNS Methods.}
\looseness=-1
Motivated by the observed diversity and complementarity of standalone ANNS methods, we investigate the effectiveness of \emph{index pairing}: a simple yet potentially powerful paradigm, in which two indices operate independently and their approximate $k$NN results are merged. Pairing requires no architectural changes or cross-index coordination, making it an attractive strategy for leveraging the complementary results and strengths identified in RQ1--RQ4. We begin by evaluating the effectiveness of combining two methods within the same category, such as two product quantization methods or two graph-based indices:

\noindent{\em \textbf{RQ5.} 
\saminICDE{Can pairing different ANNS methods within the same category outperform their standalone counterparts?}
}

Even within the same category of ANNS methods, design choices
like the clustering strategy, traversal heuristics, or partition granularity
can lead to notable behavioral differences. RQ5 asks
whether such intra-family diversity is sufficient to yield significant improvements in a pairing of indices from the family.
Observing possible limits of intra-family pairings naturally leads to the question of whether cross-family combinations can provide stronger gains:

\noindent{\em \textbf{RQ6.} 
\saminICDE{Can pairing ANNS methods from different categories outperform their standalone counterparts?}
}

Inter-category pairings combine fundamentally different algorithmic behaviors and therefore exhibit greater potential for complementarity in their search results. Such couplings parallel pairing strategies in multi-engine retrieval systems, where heterogeneity itself becomes a source of strength.

Having evaluated homogeneous and heterogeneous pairing, we next examine how execution modes affect pairing effectiveness under different resource constraints. Parallel execution probes both indices simultaneously, reducing latency through concurrency, whereas sequential execution maintains a single-index resource footprint at the cost of potentially higher latency. This trade-off motivates our next research question:

\noindent{\em \textbf{RQ7.} 
\saminICDE{How does parallel versus sequential execution affect pairing performance relative to standalone indices?}
}

Finally, motivated by the fact that tuning an individual ANNS index can be tedious and its optimal parameters do not always generalize across datasets (RQ3),
we question 
whether we can replace an individual tuned index by an untuned ANNS index pair and still achieve good performance.

\noindent{\em \textbf{RQ8.} 
Can combining two ANNS indices that have not been tuned for a specific dataset match or outperform a well-tuned standalone index on that dataset?
}

\saminICDE{Although pairing two ANNS indices introduces additional storage overhead, both indices can share the underlying vector data while maintaining their respective index structures. We therefore investigate whether shared vector storage can reduce storage requirements while preserving query efficiency and construction performance.}

\saminICDE{\noindent{\em \textbf{RQ9.}
To what extent can shared vector storage reduce the storage overhead of index pairing without compromising query performance and construction cost?}}

Together, the nine RQs motivate and guide our evaluation of ANNS index pairing.

\section{Experimental Settings}
\label{sec:exp_setting}
This section describes the experimental setup, the evaluated ANNS methods, evaluation procedures, and dataset overview. 

\stitle{Experimental Environment.} All experiments were conducted on an Ubuntu 22.04.3 LTS server with 1 TB RAM and two 64-core AMD EPYC 7713 CPUs (2 GHz), using a single core per method for consistency.

\stitle{ANNS Methods.}
We experimentally compare representative ANNS methods from four categories (Table~\ref{tab:anns_qualitative}): hashing (PM-LSH, DB-LSH), quantization (PQ, OPQ, IVFPQ, VAQ), graph (HNSW, NSG, FLATNAV), and tree (ANNOY, SCANN). We select methods available within a common codebase that do not require specialized hardware (e.g., AVX-512). These methods also serve as components in index pairing.
\saminsigmodref{Recall that our objective is not to benchmark or compare ANNS algorithms, but to evaluate the effectiveness of index pairing across representative methods from different ANNS families.}
Although our study uses a limited set of ANNS indices, we believe that the demonstrated benefits of \method generalize for pairings that involve unselected ANNS methods.
We use publicly available C++ implementations from official repositories \cite{facebookresearch_faiss,spotify_annoy,9835314,Jacyhust_PMLSH,Jacyhust_DBL-LSH,google_research_scann,BlaiseMuhirwa_flatnav} and release our complete benchmarking testbed and integrated implementations in a GitHub repository to ensure reproducibility \cite{TheDatumOrg_pairedANNS_2025}.

\begin{table}
\centering
\small
\caption{\rev{\textbf{Qualitative overview of ANNS families.}}}
\label{tab:anns_qualitative}
\renewcommand{\arraystretch}{1.0}
\setlength{\tabcolsep}{8pt}
\resizebox{\columnwidth}{!}{
\begin{tabular}{@{} l l l @{}}
\toprule
\textbf{Category} & \textbf{Methods} & \textbf{Key Trade-offs} \\
\midrule
\addlinespace[4pt]
Graph        & HNSW \cite{DBLP:journals/pami/MalkovY20}, NSG \cite{DBLP:journals/pvldb/FuXWC19},\newline FLATNAV \cite{BlaiseMuhirwa_flatnav} & High recall. Fast search. Slow construction. High memory footprint. \\
\addlinespace[6pt]
Quantization & VAQ \cite{9835314}, PQ \cite{DBLP:journals/pami/JegouDS11},\newline OPQ \cite{DBLP:conf/cvpr/GeHK013}, IVFPQ \cite{DBLP:journals/pami/JegouDS11}  & Low memory footprint. Fast search. Lossy compression. \\
\addlinespace[6pt]
Hashing      & PM-LSH \cite{10.14778/3377369.3377374},\newline DB-LSH \cite{10184454}       & Fast construction. Low memory footprint. Slow search. \\
\addlinespace[6pt]
Tree         & SCANN \cite{Sun2020_ScaNN},\newline ANNOY \cite{spotify_annoy}        & Fast construction. Low memory footprint. Degrade in high dimensions. \\
\addlinespace[4pt]
\bottomrule
\end{tabular}}
\end{table}

\begin{table}
\centering
\setlength{\tabcolsep}{4pt}
\caption{\rev{Dataset statistics (ID and OOD). Datasets in \textbf{bold} font are selected as representatives,
capturing diversity in modality, scale, and distribution.
}}
\label{tab:dataset_statistics_merged}
\resizebox{\columnwidth}{!}{
\begin{tabular}{l|c|c|c|c}
\hline
\textbf{Dataset} & \textbf{\# Vectors} & \textbf{Dimensionality} & \textbf{RC} & \textbf{Data Type} \\
\hline
\hline
\rowcolor{gray!20}\multicolumn{5}{c}{ID Datasets} \\
\hline
\textbf{AUDIO} \cite{8681160}  & 53,387 & 192 & 2.56 & Audio  \\
\textbf{MILLIONSONG} \cite{8681160}     & 992,272   & 420 & 3.66   & Audio  \\
YAHOOMUSIC \cite{9101374} & 136,736 & 300 & 1.82 & Audio \\
AGNEWS \cite{ag_news} & 769,382 & 1024 & 1.55 & Text \\
\textbf{ARXIV} \cite{arxiv_org_submitters_2024} & 1,000,000 & 768 & 1.60 & Text \\
CCNEWS \cite{jaasaari2025vibe} & 495,328 & 768 & 1.60 & Text \\
GLOVE \cite{8681160}     & 1,192,514 & 100 & 1.60 & Text   \\
\textbf{GOOGLE-AQ} \cite{gooaq2021} & 1,000,000 & 768 & 1.58 & Text \\
\textbf{DEEP} \cite{8681160}      & 1,000,000 & 256 & 1.78 & Image  \\
\textbf{IMAGENET} \cite{8681160}    & 2,340,373 & 150 & 2.49 & Image  \\
MNIST \cite{8681160}     & 69,000   & 784 & 2.00   & Image  \\
NOTRE \cite{8681160}      & 332,668 & 128 & 2.20 & Image  \\
NUSWIDE \cite{8681160}  & 268,643 & 500  & 1.58 & Image   \\
\textbf{SIFT} \cite{DBLP:journals/pami/JegouDS11}      & 1,000,000 & 128 & 2.26 & Image  \\
SUN \cite{8681160}     & 79,106 & 512 & 1.78  & Image   \\

\hline
\hline
\rowcolor{gray!20}\multicolumn{5}{c}{OOD Datasets} \\
\hline
\textbf{LAION} \cite{jaasaari2025vibe} & 1,000,000  & 512 & 1.11  & Text-to-Image \\
\textbf{LLAMA} \cite{gradientlongcontextllama3} & 256,921 & 128 & 1.27  & Text-to-Image \\
MSCOCO \cite{lin2015microsoftcococommonobjects} & 282,360 & 768 & 1.03  & Text-to-Image \\
\textbf{YANDEX} \cite{jaasaari2025vibe} & 1,000,000 & 200& 1.29  & Text-to-Image \\
YI \cite{jaasaari2025vibe} & 1,000,000 & 200 & 1.20  & Text-to-Image \\

\hline
\end{tabular}
}
\end{table}

\stitle{Datasets.} \rev{
We employ 20 public datasets \cite{8681160,Lowe2004DistinctiveIF,jaasaari2025vibe} that vary in scale, dimensionality, and distribution characteristics (Table~\ref{tab:dataset_statistics_merged}), including 15 in-distribution (ID) datasets and 5 out-of-distribution (OOD) datasets.
Each dataset includes both data and query vectors, enabling a consistent and reproducible experimental setup.
In the ID datasets, query and data vectors are drawn from the same underlying distribution. In contrast, in the OOD datasets, query vectors follow a different distribution from the indexed data points. 
OOD scenarios arise from distribution shifts between queries and the corpus, commonly in multi-modal retrieval (e.g., text-to-image) where query and database vectors differ in modality despite sharing the same embedding space.
Datasets in \textbf{bold} font are the 10 representative datasets selected to capture diversity in modality, scale, and distribution characteristics.
While our aggregate analysis covers all 20 datasets, detailed per-dataset results are reported for these representative datasets due to space constraints.
Relative Contrast (RC) \cite{10.1145/3711896.3737383} measures the distinguishability of nearest neighbors from average data points. Lower RC indicates harder queries, as nearest-neighbor distances approach the average distance, reducing separability.
}

\stitle{Performance measures.}
We evaluate ANNS accuracy using recall@$k$, the fraction of retrieved neighbors that belong to the exact $k$ nearest neighbors. We also measure search throughput in queries per second (QPS) and index construction cost.

\stitle{Workloads.}
Unless otherwise specified, each dataset is evaluated using a workload of 200 queries. 
All recall values reported in this study are computed as the average across all queries.
For the nineteen datasets, we directly adopt the query sets provided by the original benchmark without any modification. For the SIFT dataset, we use the standard query set distributed with the public SIFT1M repository \cite{corpus-texmex}. Thus, all query workloads are fixed, externally defined, and consistent with prior ANNS studies. In addition, we set the default number of nearest neighbors to $k = 20$, following configurations commonly used in earlier ANNS evaluations~\cite{8681160,10.5555/3600270.3602531}.

\section{Trade-offs and Complementarity of ANNS methods (RQ1--RQ4)}
\label{sec:5}

\subsection{Comparison of ANNS Methods (RQ1)}
\label{sec:no_method_win_all}\label{sec:no_graph_method_win_all}

\begin{figure}[t]
    \centering
    \includegraphics[width=0.99\linewidth]{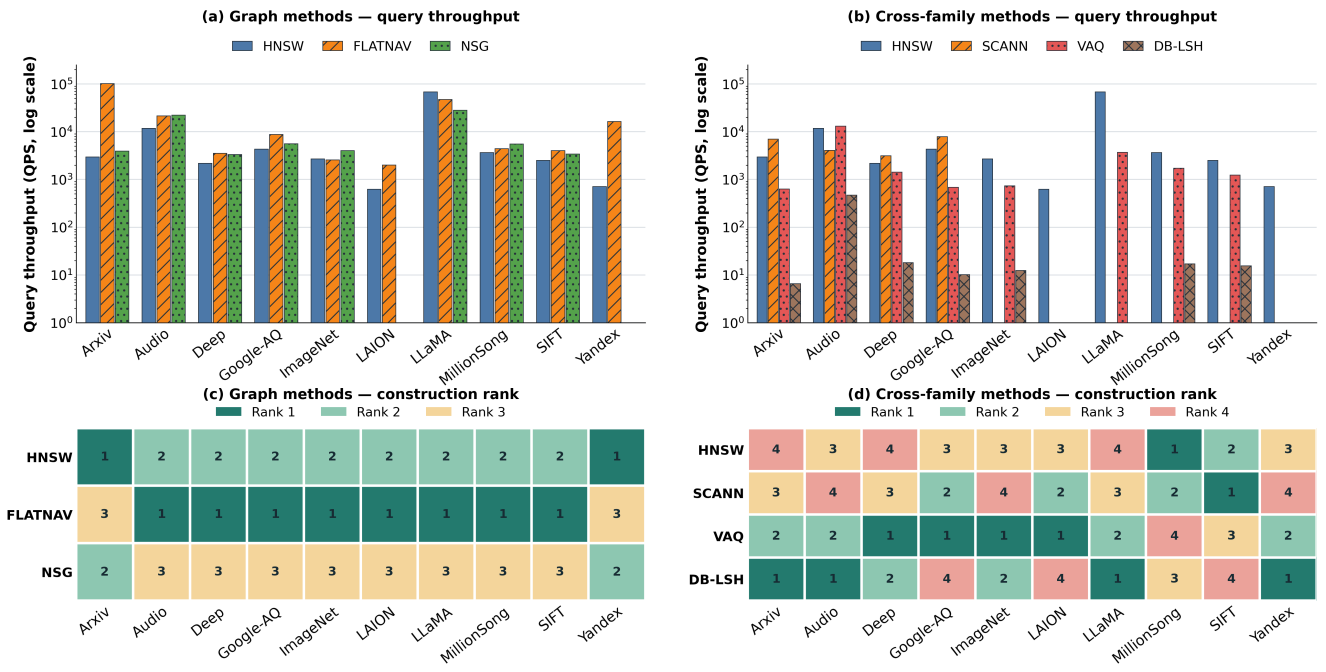}
    \caption{\rev{Comparative performance of ANNS methods across datasets considering QPS and construction time (recall $\geq 0.9$).}
} 
    \label{fig:homo-no-universal-ann-method}
\end{figure}

\looseness=-1
\saminsigmodref{
In the first experiment, we answer RQ1 by comparing (i) representative graph-based methods and (ii) representative methods from different ANNS categories across 10 datasets (Figure~\ref{fig:homo-no-universal-ann-method}). Figures~\ref{fig:homo-no-universal-ann-method}(a)–\ref{fig:homo-no-universal-ann-method}(b) show query throughput, while Figures~\ref{fig:homo-no-universal-ann-method}(c)–\ref{fig:homo-no-universal-ann-method}(d) show construction-time rankings. Each method is tuned to obtain Pareto frontiers for QPS–Recall and Construction-Time–Recall, from which we report QPS and construction time at Recall@$k=0.9$.
Following prior work~\cite{8681160}, methods that cannot reach Recall@$k=0.9$ receive zero QPS and the worst construction-time rank.

\looseness=-1
The results show significant performance variation across datasets. Among the graph-based methods, FLATNAV achieves the highest QPS on ARXIV, DEEP, GOOGLE-AQ, LAION, SIFT, and YANDEX, whereas NSG performs best on AUDIO, IMAGENET, and MILLIONSONG. HNSW achieves the highest QPS on LLAMA. 
For construction time, FLATNAV leads on eight datasets and HNSW on ARXIV and YANDEX, while NSG is generally the most expensive.
A similar degree of heterogeneity is observed across method categories. HNSW achieves the highest QPS on IMAGENET, LAION, LLAMA, MILLIONSONG, SIFT, and YANDEX. SCANN performs best on ARXIV, DEEP, and GOOGLE-AQ, while VAQ achieves the highest throughput on AUDIO. Although DB-LSH generally provides substantially lower query throughput, it achieves the best construction-time rank on ARXIV, AUDIO, LLAMA, and YANDEX. VAQ constructs the fastest index on DEEP, GOOGLE-AQ, IMAGENET, and LAION, while HNSW and SCANN rank first on MILLIONSONG and SIFT, respectively.
Overall, the most query-efficient method often incurs a higher construction cost. Although the figure reports results for ten representative datasets, the same trend persists across the broader benchmark: no ANNS method consistently dominates across datasets and efficiency metrics.
}

\subsection{Complementarity Analyses (RQ2)} \label{sec:complementary}
\begin{figure}[]
    \centering
    \includegraphics[width=0.9\linewidth]{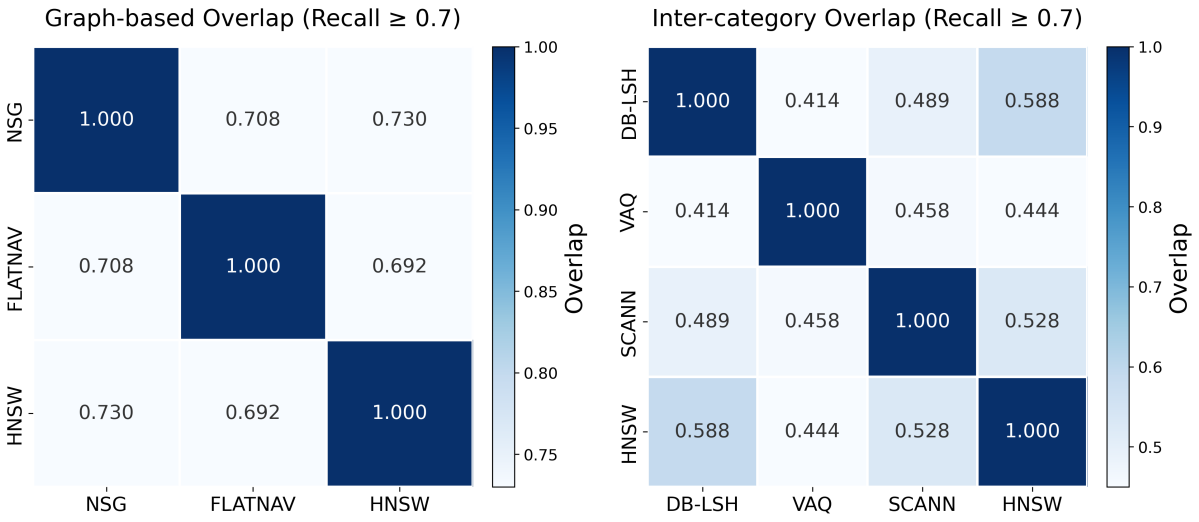}
    \caption{\rev{
    Average pairwise Jaccard similarity of retrieved true neighbors (recall $\geq 0.7$) across datasets. Moderate overlap reveals complementarity in \textbf{homogeneous} (left) and \textbf{heterogeneous} (right) pairs.
    }}
    \label{fig:complmentarity}
\end{figure}
In the next experiment, we investigate the complementarity of the approximate $k$NN results found by each representative method (RQ2).
For this experiment, we select configurations that achieve recall values close to 0.7.
For each method and query, we define the \emph{true NNs} as the retrieved neighbors that belong to the exact $k$NN set. We then measure the Jaccard similarity between the true NN sets of each method pair, averaging across all queries and datasets to obtain a single similarity score per pair.
\rev{Figure~\ref{fig:complmentarity} shows the resulting Jaccard similarity matrix.
Graph-based methods exhibit overlap between 69\% and 73\%, 
showing that different methods recover noticeably different portions of the exact NNs.}
The similarity values between methods in different categories range from \rev{41\% to 59\%}, indicating an even smaller degree of overlap in their retrieved neighbors.  
These discrepancies stem from the distinct inductive biases of each method (e.g., graph traversal dynamics, quantization distortion, hash bucket boundaries, or projection-driven candidate filtering), which make them preferentially retrieve different regions of the search space. More importantly, while method pairs share some neighbors, they do not recover the same ones consistently, revealing substantial complementarity: each ANNS method identifies true neighbors that others miss. As a result, combining methods from different categories can provide more comprehensive neighborhood coverage and more robust performance across heterogeneous datasets than any single approach alone.

\saminICDE{
To assess whether complementarity arises from randomness, we conduct two experiments across 20 datasets. First, two HNSW indices with identical configurations but different construction seeds yield an average true-neighbor overlap of 86.92\%, substantially higher than distinct-method pairs. Second, a single NSG index with two random entry points yields an even higher overlap of approximately 94\%. These findings suggest that methodological and structural diversity, rather than construction randomness or different search entry points, primarily drives complementarity.
}

\subsection{Hyperparameter Generalization (RQ3)} \label{sec:hyperparam-generalization}

We now investigate the degree to which a tuned method for a specific dataset performs similarly on others (RQ3). 
For this experiment, we tuned HNSW on the \rev{MILLIONSONG} dataset and obtained three hyperparameter sets $p_1, p_2, p_3$, to achieve a minimum recall of $0.5,0.7,0.9$, respectively, while having as high QPS as possible.
These three configurations---one per target level---are then applied {\em as is} to all remaining datasets to assess their cross-dataset robustness. Table~\ref{tab:recall_heatmap} shows 
the recall levels that 
$p_1, p_2, p_3$  achieve on the other datasets.
The results reveal that configurations tuned on \rev{MILLIONSONG satisfy the target recall on some datasets (e.g., AUDIO and partially LLAMA)} but fail to generalize on many others, demonstrating that HNSW hyperparameters optimized on a single dataset do not reliably transfer across diverse data distributions. However, our findings generalize beyond HNSW and hold for other indices as well; we omit these additional results due to space constraints. \rev{This lack of transferability highlights that relying on a single tuned method requires tedious, data-specific tuning. This limitation motivates our PairedANNS paradigm: rather than investing effort in tuning a single index, pairing two untuned indices can exploit their naturally distinct search behaviors while avoiding the fragility of dataset-specific configurations (as evaluated in Section \ref{sec:paired_anns}).}

\begin{table}[t]
\centering
\caption{
\rev{Recall achieved across datasets using HNSW configurations ($p_1$, $p_2$, $p_3$) tuned on \textit{MILLIONSONG} for target recall levels 0.5, 0.7, and 0.9, respectively. Gray cells indicate cases where the target recall is not met.}
}
\label{tab:recall_heatmap}
\small
\resizebox{0.99\columnwidth}{!}{
\begin{tabular}{l ccc}
\toprule
\textbf{Dataset} & \textbf{$\mathbf{p_1}$ (0.5)} & \textbf{$\mathbf{p_2}$ (0.7)} & \textbf{$\mathbf{p_3}$ (0.9)} \\
\midrule

ARXIV        & \cellcolor{gray!20}0.4326  & \cellcolor{gray!20}0.6056  & \cellcolor{gray!20}0.7345  \\

AUDIO        & 0.7730   & 0.9140   & 0.9668   \\

DEEP         & \cellcolor{gray!20}0.3725  & \cellcolor{gray!20}0.6123  & \cellcolor{gray!20}0.7395  \\

GOOGLE-AQ        & \cellcolor{gray!20}0.3884  & \cellcolor{gray!20}0.6347  & \cellcolor{gray!20}0.7607  \\

IMAGENET     & \cellcolor{gray!20}0.3640  & \cellcolor{gray!20}0.5718  & \cellcolor{gray!20}0.7345  \\

LAION        & \cellcolor{gray!20}0.1973  & \cellcolor{gray!20}0.3893  & \cellcolor{gray!20}0.4878  \\

LLAMA        & 0.5346   & 0.8531   & \cellcolor{gray!20}0.8942  \\

SIFT         & \cellcolor{gray!20}0.3223  & \cellcolor{gray!20}0.5447  & \cellcolor{gray!20}0.6914  \\

YANDEX       & \cellcolor{gray!20}0.2182  & \cellcolor{gray!20}0.3987  & \cellcolor{gray!20}0.4937  \\

\midrule
MILLIONSONG (tuned) & 0.5623 & 0.7933 & 0.9010 \\

\bottomrule
\end{tabular}
}
\end{table}

\subsection{\saminsigmodref{Cost Complementarity Analysis (RQ4)}}
\label{sec:complementary_strength}
\saminICDE{
Rather than identifying an overall winner, we seek methods with complementary strengths that are promising pairing candidates (RQ4).
For each method pair, we assess \saminICDE{QPS} and construction-cost trade-offs across recall levels and measure complementarity using Pareto-based domination rates.}

\subsubsection{Pareto-Based Domination Rate}
We assess domination separately for query latency $t_q$ and construction time $t_c$, using Recall@$k$ as the independent variable. Let $I_{\mathcal{A}} = [x_{\min}^{\mathcal{A}}, x_{\max}^{\mathcal{A}}]$ denote the observed recall range of configuration $\mathcal{A}$, and $m(x;\mathcal{A})$ its interpolated cost at recall $x$, for $m \in \{t_q,t_c\}$. For configurations $\mathcal{A}$ and $\mathcal{B}$, the \emph{Pareto domination rate} is the fraction of $I_{\mathcal{A}} \times I_{\mathcal{B}}$ where $\mathcal{A}$ achieves lower cost:
\[
D_m(\mathcal{A},\mathcal{B}) =
\frac{
\lambda\bigl(\{(x,y)\in I_{\mathcal{A}}\times I_{\mathcal{B}} :
m(x;\mathcal{A}) < m(y;\mathcal{B})\}\bigr)
}{
\lambda(I_{\mathcal{A}}\times I_{\mathcal{B}})
}.
\]
We denote query and construction latency domination rates by $D_{t_q}(\mathcal{A},\mathcal{B})$ and $D_{t_c}(\mathcal{A},\mathcal{B})$, respectively. Higher values indicate stronger domination by $\mathcal{A}$ over $\mathcal{B}$ in the corresponding metric. Pairs exhibiting domination in different metrics demonstrate complementary strengths, making them promising pairing candidates.
Table~\ref{tab:domination_rates} reports these Pareto domination rates averaged across all \rev{20} datasets.

\begin{table}[t]
\centering
\small
\setlength{\tabcolsep}{2.7pt}
\caption{
\rev{Pareto domination rates for query latency
$D_{t_q}(\mathcal{A},\mathcal{B})$ and construction latency
$D_{t_c}(\mathcal{A},\mathcal{B})$.
A larger value means method $\mathcal{A}$ attains lower latency
than $\mathcal{B}$ over a broader recall range.
Winning domination rates appear in \textbf{bold}.}
}
\label{tab:domination_rates}

\begin{tabular}{c c c cc}
\toprule
\textbf{Category} &
\textbf{Model $\mathcal{A}$} &
\textbf{Model $\mathcal{B}$} &
$D_{t_q}(\mathcal{A},\mathcal{B})$ &
$D_{t_c}(\mathcal{A},\mathcal{B})$ \\
\midrule

\rowcolor{gray!15}
\multicolumn{5}{c}{\textbf{Homogeneous Pairwise Comparison}} \\
\midrule

\multirow{3}{*}{\textbf{Graph}}
    & FLATNAV & NSG  & 0.476 & \textbf{1.000} \\
    & NSG     & HNSW & \textbf{0.910} & 0.007 \\
    & FLATNAV & HNSW & \textbf{0.671} & \textbf{0.998} \\
\midrule

\multirow{3}{*}{\textbf{Quantization}}
    & VAQ & IVFPQ & \textbf{0.978} & \textbf{0.607} \\
    & VAQ & OPQ   & \textbf{0.996} & \textbf{0.890} \\
    & VAQ & PQ    & \textbf{1.000} & \textbf{0.600} \\
\midrule

\multirow{1}{*}{\textbf{Hash}}
    & PM-LSH & DB-LSH & 0.198 & \textbf{0.974} \\
\midrule

\multirow{1}{*}{\textbf{Tree}}
    & SCANN & ANNOY & \textbf{0.997} & 0.267 \\
\midrule

\rowcolor{gray!15}
\multicolumn{5}{c}{\textbf{Heterogeneous Pairwise Comparison}} \\
\midrule

\multirow{1}{*}{\textbf{Graph+Quantization}}
    & HNSW & VAQ & \textbf{0.848} & 0.377 \\
\midrule

\multirow{1}{*}{\textbf{Graph+Tree}}
    & FLATNAV & SCANN   & \textbf{0.548} & \textbf{0.875} \\
\bottomrule
\end{tabular}
\end{table}

\saminsigmodref{
\subsubsection{Complementary and Dominant Cases}

The domination-rate analysis identifies method pairs with complementary cost characteristics rather than a universally superior method. Several \emph{homogeneous} pairs exhibit this behavior. For example, NSG–HNSW and NSG–FLATNAV show opposite strengths: NSG more often achieves lower query latency, whereas HNSW and FLATNAV more often achieve lower construction cost. Similar trade-offs appear in PM-LSH–DB-LSH, where PM-LSH favors construction and DB-LSH favors query performance, and in SCANN–ANNOY, where SCANN excels in query efficiency and ANNOY in index construction. These complementary strengths make them natural pairing candidates.
Complementarity also extends across ANN families. The HNSW–VAQ pair illustrates this trade-off: HNSW more frequently provides lower query latency,
while VAQ more often offers lower construction cost. Since each method dominates a different cost dimension, the pair is a strong \emph{heterogeneous} pairing candidate.
\saminICDE{In contrast, FLATNAV--SCANN exhibits asymmetric dominance, with FLATNAV outperforming SCANN in both QPS and construction latency. This suggests limited cost complementarity, although their distinct indexing strategies may still provide complementary search results.}

\subsubsection{Non-Complementary Case}

Not all method pairs exhibit complementarity. Within the quantization family, VAQ–IVFPQ, VAQ–OPQ, and VAQ–PQ show domination rates near one for both query and construction costs, indicating consistent dominance by one method. Thus, these pairs have limited potential to improve the recall–cost frontier.
}

\section{The \method Paradigm (RQ5--RQ8)}
\label{sec:paired_anns}

\begin{figure}[t]
    \centering
    \includegraphics[width=0.99\linewidth]{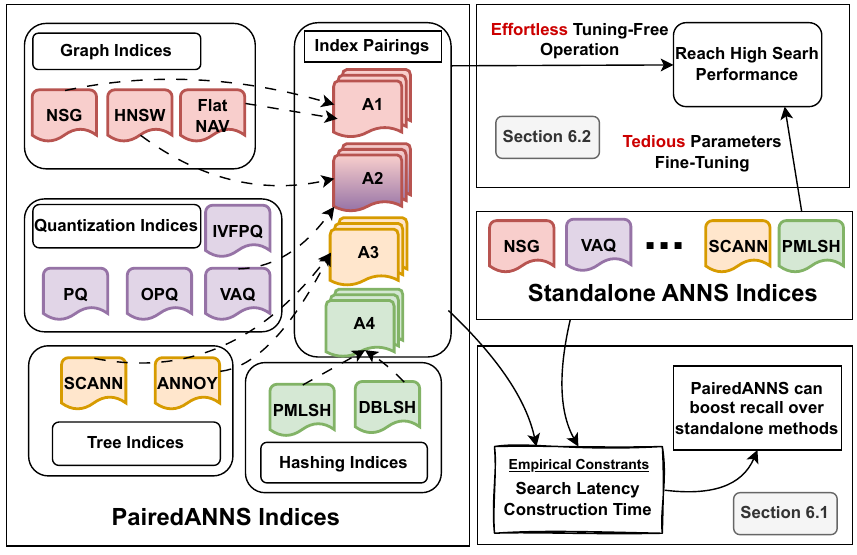}
    \caption{
    Illustration of index pairing in \method. Each pairing combines two ANNS indices and evaluates their joint recall–latency performance under empirical constraints.
    } 
    \label{fig:polyvectordb-overview}
\end{figure}

Section~\ref{sec:5} demonstrated substantial complementarity among ANNS methods across datasets and budgets, motivating index pairing to improve accuracy–latency trade-offs. Building on these findings, we introduce \method, a conceptual paradigm that extends the vector search design space from standalone indices to two-index pairings.
Figure~\ref{fig:polyvectordb-overview} illustrates \method. 
The index pairing paradigm defines a unified space of \emph{pairing candidates} and provides a framework for evaluating the performance of ANNS index pairings
under different search and construction constraints.  
We investigate two types of pairings:

\begin{itemize}[noitemsep,topsep=0pt,parsep=0pt,partopsep=0pt,leftmargin=0.5cm]
    \item \textbf{Homogeneous pairings}, which include indices from the same algorithmic family—for example, NSG-HNSW for graphs. Homogeneous pairings capture intra-family diversity, such as variations in graph structure or quantization.

    \saminsigmodref{\item \textbf{Heterogeneous pairings}, represented by HNSW+VAQ (graph+quantization) and SCANN+FLATNAV (tree+graph). Prior work has demonstrated that integrating quantization into graph-based indices can improve memory and distance-computation efficiency~\cite{10.1145/3709730, PyGlass}. We select HNSW and VAQ for their strong performance within their respective families~\cite{10.14778/3476249.3476255, 9835314}. We additionally consider SCANN+FLATNAV to investigate complementarity between partition-based search and graph traversal, which employ distinct strategies for identifying nearest neighbors. Together, these pairings capture two structurally distinct forms of cross-family complementarity without requiring an exhaustive evaluation of all inter-family combinations.}

\end{itemize}

Using a pairing requires that both indices have been constructed.
\rev{
For the paired index, a query is issued to both constituent indices, each returning its top-$k$ results. These are merged into a unified candidate set of at most $2k$ vectors (often fewer due to overlap, as shown in Figure~\ref{fig:complmentarity}, where method pairs share 41\%–73\% of true neighbors). The distances between each candidate and the query are recomputed, and the final top-$k$ nearest neighbors are obtained through re-ranking.
For a fair comparison of standalone indices with pairings, each standalone index retrieves $2k$ candidates, from which the final top-$k$ results are selected after re-ranking.
}
\saminICDE{Query latency includes index search, candidate merging, distance recomputation, and re-ranking. In parallel execution, query and construction latencies are the maximum of the respective constituent latencies, with query latency additionally including merging, distance recomputation, and re-ranking overhead.}

\subsection{Evaluation of Pairings (RQ5--RQ7)}\label{sec:eval:pairings}

In this section, we experimentally investigate
how different methods from the same (RQ5) or different  (RQ6) categories complement one another and how paired configurations behave under parallel and sequential execution settings (RQ7).  

\subsubsection{Experimental Settings} \label{sec:experimental-settings}
\paragraph{\textbf{Objective Function}}
To fairly compare standalone and paired indices, we require a unified metric that can jointly assess retrieval quality, query efficiency, and construction cost under realistic deployment constraints.
For each query $q \in \mathcal{Q}$, let $N_k(q)$ and $\hat{N}_k(q;\mathcal{A})$ denote the ground-truth and retrieved $k$ nearest neighbors, respectively. We measure retrieval quality by average recall@$k$:
\[
\text{Recall@}k(\mathcal{A};\mathcal{Q}) =
\frac{1}{|\mathcal{Q}|}
\sum_{q\in\mathcal{Q}}
\frac{|N_k(q)\cap \hat{N}_k(q;A)|}{k}.
\]
To compare configurations under practical constraints, we maximize recall subject to query and construction latency budgets, where $t_q(\mathcal{A})$ and $t_c(\mathcal{A})$ denote the average query time and index construction time of configuration $\mathcal{A}$, respectively:
\[
\max_\mathcal{A}\; \text{Recall@}k(\mathcal{A};\mathcal{Q}), \text{subject to}\quad
t_q(\mathcal{A})\le T_q \land
t_c(\mathcal{A})\le T_c.
\]

\paragraph{\textbf{Evaluation Measures}}
To compare standalone methods and pairings under this objective, we report three aggregate measures.
For each dataset $D$, let 
\[
\begin{aligned}
R^{\mathrm{std}}_D  &= \max_{\mathcal{A}\in\mathcal{F}^{\mathrm{std}}_D}  \text{Recall@}k(\mathcal{A});
R^{\mathrm{pair}}_D &= \max_{\mathcal{A}\in\mathcal{F}^{\mathrm{pair}}_D} \text{Recall@}k(\mathcal{A}).
\end{aligned}
\]
where $\mathcal{F}^{\mathrm{std}}_D$ and $\mathcal{F}^{\mathrm{pair}}_D$ denote the sets of all feasible standalone and paired configurations on dataset $D$ under the latency budgets $(T_q, T_c)$.
We then define
\[
\bar{R}_{\mathrm{std}} = \frac{1}{|\mathcal{D}|}\sum_{D\in\mathcal{D}} R^{\mathrm{std}}_D,
\qquad
\bar{R}_{\mathrm{pair}} = \frac{1}{|\mathcal{D}|}\sum_{D\in\mathcal{D}} R^{\mathrm{pair}}_D,
\]
which summarize the average best recall of feasible standalone and paired indices across all datasets $\mathcal{D}$.
Finally, we measure for how many datasets index pairing is beneficial:
\[
N_{\mathrm{win}}
= \bigl|\{\,D\in\mathcal{D} : R^{\mathrm{pair}}_D > R^{\mathrm{std}}_D \,\}\bigr|.
\]

\rev{
\paragraph{\textbf{Parallel vs.\ Sequential}}
We evaluate index pairing under two execution settings for search and construction. In the \textit{parallel setting}, both indices are built and searched concurrently, leveraging modern multi-core hardware to assess pairing performance when sufficient computational resources are available.
In contrast, the \textit{sequential setting} executes construction and search operations {\em one after the other}, ensuring that the pairing consumes the same computational resources as a standalone method. This setting enables a fair comparison by controlling for resource usage and isolating the algorithmic benefits of pairing.
Together, these two settings allow us to evaluate both (i) the maximum attainable performance of pairing under abundant resources and (ii) its practical efficiency under resource-constrained conditions.
}

\paragraph{\textbf{Relaxed vs.\ Tight Constraints}}
We evaluate \method indices under query-latency and construction-time constraints $(T_q, T_c)$. For each dataset, we derive these thresholds from the empirical latency distributions $\{t_q(\mathcal{A}_i)\}$ and $\{t_c(\mathcal{A}_i)\}$ of all tested configurations $\mathcal{A}_i$. Given a percentile parameter $pc$, we set $T_q$ and $T_c$ to the corresponding percentiles of these distributions, ensuring dataset-adaptive constraints.
\rev{
We consider two profiles: \emph{tight} ($pc=0.25$), restricting query and construction latencies to their lowest 25\%, and \emph{relaxed} ($pc=0.50$), allowing latencies within their lowest 50\%. These profiles represent stringent and moderate resource budgets, respectively, enabling us to assess pairing under varying cost constraints.
}

\begin{table}[t]
\centering
\small
\caption{
\rev{
\looseness=-1
Comparison between standalone and paired configurations under two constraints ($p_c = 0.25$ and $p_c = 0.5$).
$\bar{R}_{\mathrm{std}}$ and $\bar{R}_{\mathrm{pair}}$ denote the average best recall of standalone and paired configurations, and $N_{\mathrm{win}}$ counts the number of datasets (out of 20) where pairing outperforms standalone.
Easy/Hard correspond to datasets with $\mathrm{RC}$ above/below the median (1.6).
Entries are bold when pairing improves recall or $N_{\mathrm{win}} > 10$.
A dash (-) indicates that no configuration satisfies the constraints.
}
}
\label{tab:standalone-vs-pairing}

\begin{subtable}[t]{0.50\textwidth}
\centering
\scriptsize
\setlength{\tabcolsep}{0pt}

\caption{Relaxed Constraint ($p_c = 0.5$)}
\label{tab:standalone-relaxed}

\resizebox{0.95\linewidth}{!}{
\begin{tabular}{c l || c c || c c || c c || c c || c c c}
\toprule
\multirow{2}{*}{\textbf{Category}} &
\multirow{2}{*}{\textbf{Setting}} &
\multicolumn{2}{c||}{\textbf{Easy}} &
\multicolumn{2}{c||}{\textbf{Hard}} &
\multicolumn{2}{c||}{\textbf{ID}} &
\multicolumn{2}{c||}{\textbf{OOD}} &
\multicolumn{3}{c}{\textbf{All Queries}} \\

\cmidrule(lr){3-4}
\cmidrule(l){5-6}
\cmidrule(l){7-8}
\cmidrule(l){9-10}
\cmidrule(l){11-13}

& &
$\bar{R}_{\mathrm{std}}$ & $\bar{R}_{\mathrm{pair}}$ &
$\bar{R}_{\mathrm{std}}$ & $\bar{R}_{\mathrm{pair}}$ &
$\bar{R}_{\mathrm{std}}$ & $\bar{R}_{\mathrm{pair}}$ &
$\bar{R}_{\mathrm{std}}$ & $\bar{R}_{\mathrm{pair}}$ &
$\bar{R}_{\mathrm{std}}$ & $\bar{R}_{\mathrm{pair}}$ & $N_{\mathrm{win}}$ \\

\midrule

\rowcolor{gray!15}
\multicolumn{13}{c}{\textbf{Homogeneous Pairings}} \\
\midrule

\multirow{2}{*}{Graph}
& Parallel
& 0.94 & \textbf{0.96}
& 0.82 & \textbf{0.88}
& 0.90 & \textbf{0.93}
& 0.82 & \textbf{0.88}
& 0.87 & \textbf{0.92} & \textbf{18} \\

& Sequential
& 0.97 & 0.96
& 0.90 & 0.87
& 0.93 & 0.92
& 0.92 & 0.87
& 0.91 & 0.89 & 6 \\

\midrule

\multirow{2}{*}{Hash}
& Parallel
& 0.84 & \textbf{0.90}
& 0.65 & \textbf{0.77}
& 0.78 & \textbf{0.88}
& 0.59 & \textbf{0.69}
& 0.74 & \textbf{0.83} & \textbf{19} \\

& Sequential
& 0.88 & \textbf{0.89}
& 0.71 & \textbf{0.74}
& 0.85 & \textbf{0.86}
& 0.60 & \textbf{0.67}
& 0.79 & \textbf{0.81} & \textbf{15} \\

\midrule

\multirow{2}{*}{Tree}
& Parallel
& 0.86 & \textbf{0.90}
& 0.71 & \textbf{0.75}
& 0.84 & \textbf{0.86}
& 0.58 & \textbf{0.69}
& 0.78 & \textbf{0.82} & \textbf{11} \\

& Sequential
& 0.89 & 0.85
& 0.73 & 0.73
& 0.87 & 0.82
& 0.61 & \textbf{0.67}
& 0.80 & 0.78 & 4 \\

\midrule

\rowcolor{gray!15}
\multicolumn{13}{c}{\textbf{Heterogeneous Pairings}} \\
\midrule

\multirow{2}{*}{\makecell{Graph +\\Quantization}}
& Parallel
& 0.98 & \textbf{0.99}
& 0.70 & \textbf{0.80}
& 0.92 & \textbf{0.94}
& 0.54 & \textbf{0.68}
& 0.82 & \textbf{0.88} & \textbf{15} \\

& Sequential
& 0.98 & 0.98
& 0.70 & \textbf{0.77}
& 0.92 & \textbf{0.93}
& 0.54 & \textbf{0.64}
& 0.83 & \textbf{0.87} & 10 \\

\multirow{2}{*}{\makecell{Graph +\\Tree}}
& Parallel
& 0.90 & \textbf{0.93}
& 0.80 & \textbf{0.82}
& 0.89 & \textbf{0.91}
& 0.78 & \textbf{0.83}
& 0.86 & \textbf{0.89} & \textbf{18} \\

& Sequential
& \textbf{0.93} & 0.91
& \textbf{0.87} & 0.74
& \textbf{0.91} & 0.88
& \textbf{0.88} & 0.72
& \textbf{0.90} & 0.84 & 3 \\

\bottomrule
\end{tabular}
}
\end{subtable}

\hfill

\begin{subtable}[t]{0.50\textwidth}
\centering
\scriptsize
\setlength{\tabcolsep}{0pt}
\caption{Tight Constraint ($p_c = 0.25$)}
\label{tab:standalone-tight}

\resizebox{0.95\linewidth}{!}{
\begin{tabular}{c l || c c || c c || c c || c c || c c c}
\toprule
\multirow{2}{*}{\textbf{Category}} &
\multirow{2}{*}{\textbf{Setting}} &
\multicolumn{2}{c||}{\textbf{Easy}} &
\multicolumn{2}{c||}{\textbf{Hard}} &
\multicolumn{2}{c||}{\textbf{ID}} &
\multicolumn{2}{c||}{\textbf{OOD}} &
\multicolumn{3}{c}{\textbf{All Queries}} \\

\cmidrule(lr){3-4}
\cmidrule(l){5-6}
\cmidrule(l){7-8}
\cmidrule(l){9-10}
\cmidrule(l){11-13}

& &
$\bar{R}_{\mathrm{std}}$ & $\bar{R}_{\mathrm{pair}}$ &
$\bar{R}_{\mathrm{std}}$ & $\bar{R}_{\mathrm{pair}}$ &
$\bar{R}_{\mathrm{std}}$ & $\bar{R}_{\mathrm{pair}}$ &
$\bar{R}_{\mathrm{std}}$ & $\bar{R}_{\mathrm{pair}}$ &
$\bar{R}_{\mathrm{std}}$ & $\bar{R}_{\mathrm{pair}}$ & $N_{\mathrm{win}}$ \\

\midrule

\rowcolor{gray!15}
\multicolumn{13}{c}{\textbf{Homogeneous Pairings}} \\
\midrule

\multirow{2}{*}{Graph}
& Parallel
& 0.86 & \textbf{0.90}
& 0.73 & \textbf{0.84}
& 0.81 & \textbf{0.87}
& 0.71 & \textbf{0.86}
& 0.79 & \textbf{0.87} & \textbf{18} \\

& Sequential
& 0.94 & 0.93
& 0.86 & 0.83
& 0.90 & 0.89
& 0.89 & 0.84
& 0.90 & 0.88 & 4 \\

\midrule

\multirow{2}{*}{Hash}
& Parallel
& 0.81 & \textbf{0.96}
& 0.56 & \textbf{0.66}
& 0.72 & \textbf{0.85}
& 0.52 & \textbf{0.58}
& 0.67 & \textbf{0.77} & \textbf{18} \\

& Sequential
& 0.85 & 0.78
& 0.62 & 0.57
& 0.80 & 0.70
& 0.52 & \textbf{0.57}
& 0.73 & 0.67 & 9 \\

\midrule

\multirow{2}{*}{Tree}
& Parallel
& 0.76 & \textbf{0.83}
& 0.58 & \textbf{0.69}
& 0.76 & \textbf{0.80}
& 0.37 & \textbf{0.60}
& 0.66 & \textbf{0.75} & \textbf{7} \\

& Sequential
& 0.89 & 0.84
& 0.63 & \textbf{0.65}
& 0.85 & 0.78
& 0.40 & \textbf{0.53}
& 0.71 & 0.71 & 3 \\

\midrule

\rowcolor{gray!15}
\multicolumn{13}{c}{\textbf{Heterogeneous Pairings}} \\
\midrule

\multirow{2}{*}{\makecell{Graph +\\Quantization}}
& Parallel
& 0.87 & \textbf{0.89}
& 0.61 & \textbf{0.72}
& 0.83 & \textbf{0.84}
& 0.40 & \textbf{0.62}
& 0.74 & \textbf{0.80} & \textbf{12} \\

& Sequential
& 0.89 & 0.85
& 0.61 & 0.55
& 0.84 & 0.78
& 0.38 & -
& 0.74 & 0.78 & 4 \\

\multirow{2}{*}{\makecell{Graph +\\Tree}}
& Parallel
& 0.81 & \textbf{0.85}
& 0.74 & \textbf{0.77}
& 0.84 & \textbf{0.88}
& 0.59 & \textbf{0.63}
& 0.79 & \textbf{0.82} & \textbf{12} \\

& Sequential
& \textbf{0.89} & 0.71
& \textbf{0.86} & 0.71
& \textbf{0.90} & 0.75
& \textbf{0.79} & 0.59
& \textbf{0.88} & 0.71 & 2 \\

\bottomrule
\end{tabular}
}
\end{subtable}

\end{table}

\rev{
\subsubsection{Comparison on All Queries}
\looseness=-1
We evaluate the effectiveness of index pairing under practical system constraints, where both \textit{parallel} and \textit{sequential} execution modes are considered. 
Table \ref{tab:standalone-vs-pairing} (last column) compares standalone and paired configurations on all datasets and queries. 
Pairing is highly effective under \textit{parallel} execution; under the relaxed constraint ($p_c = 0.5$), all parallel settings benefit from pairing.
This trend persists under the tight constraint ($p_c = 0.25$).
In contrast, \textit{sequential} pairing exhibits a  mixed behavior, where in less than half of the datasets 
sequential application of individual indices and merging their results can outperform a standalone method.
Taken together, these results suggest that
\textit{parallel pairing is consistently beneficial, while sequential pairing offers selective gains but lacks stability and robustness across datasets}.}

\rev{
\subsubsection{Effect of Query Hardness}
\looseness=-1
In Table \ref{tab:standalone-vs-pairing}, we divide datasets into \textit{Easy} (RC $>$ 1.6) and \textit{Hard} (RC $\leq$ 1.6) based on the median RC value (1.6) across all datasets.
Under parallel execution, index pairings consistently yield large recall gains on hard datasets compared to the gains achieved in easy datasets.
The heterogeneous \textit{Graph + Quantization} pairing has the strongest gain on hard datasets.
This is more prominent under the tighter constraint ($p_c = 0.25$). 
In contrast, sequential pairing does not exhibit consistent improvements on hard queries. 
Furthermore, Table~\ref{tab:pairing-size-dimension} evaluates the effectiveness of pairing under varying query difficulty levels, as characterized by RC in parallel settings. To systematically control query hardness, we generate query workloads with predefined RC values using the methodology of~\cite{10.1145/3711896.3737383}, which synthesizes queries from the database vectors. The same RC levels—1.25, 1.5, and 2.0—are consistently applied across all datasets to ensure a fair and comparable evaluation.
We observe that pairing consistently improves recall across all RC settings and constraint profiles, with the largest gains observed for harder queries.
Overall, 
\textit{Index pairing under parallel execution yields consistent improvements across all query difficulties, with the most pronounced gains observed for harder queries.}}
\rev{
\subsubsection{Comparison on ID and OOD Datasets}
Table~\ref{tab:standalone-vs-pairing} further examines performance under distribution shift. Parallel pairing consistently improves performance, with greater gains on OOD datasets, particularly for tree-based and heterogeneous pairings. Sequential pairing yields less consistent improvements but offers robustness benefits in certain scenarios.
}

\rev{
\subsubsection{Comparison Across Different Data Scales}

\begin{table}[t]
\centering
\small
\caption{
\rev{
Comparison between standalone and paired configurations composed exclusively of \textbf{graph-based ANNS methods} in parallel settings, under two constraint profiles ($p_c = 0.25$ and $p_c = 0.5$), across varying index sizes and RC settings. $\bar{R}_{\mathrm{std}}$ and $\bar{R}_{\mathrm{pair}}$ denote the average best recall achieved by the standalone and paired configurations, respectively.
}
}
\label{tab:pairing-size-dimension}

\resizebox{\columnwidth}{!}{
\begin{tabular}{c || c c || c c || c || c c || c c}
\toprule

\multirow{2}{*}{\makecell{\textbf{Setting}}}

& \multicolumn{4}{c||}{\textbf{Index Size}}
& \multirow{2}{*}{\makecell{\textbf{Setting}}}
& \multicolumn{4}{c}{\textbf{RC}} \\

\cmidrule(lr){2-5}
\cmidrule(lr){7-10}

& \multicolumn{2}{c}{Relaxed ($0.5$)}
& \multicolumn{2}{c||}{Tight ($0.25$)}

& 
& \multicolumn{2}{c}{Relaxed ($0.5$)}
& \multicolumn{2}{c}{Tight ($0.25$)} \\

\cmidrule(lr){2-3} \cmidrule(lr){4-5}
\cmidrule(lr){7-8} \cmidrule(lr){9-10}

& $\bar{R}_{\mathrm{std}}$ & $\bar{R}_{\mathrm{pair}}$ & $\bar{R}_{\mathrm{std}}$ & $\bar{R}_{\mathrm{pair}}$
&
& $\bar{R}_{\mathrm{std}}$ & $\bar{R}_{\mathrm{pair}}$ & $\bar{R}_{\mathrm{std}}$ & $\bar{R}_{\mathrm{pair}}$ \\

\midrule


0.1M
& 0.944 & \textbf{0.965} & 0.888 & \textbf{0.934}
& 1.25 (Hard)
& 0.621 & \textbf{0.701} & 0.552 & \textbf{0.630} \\

0.5M
& 0.927 & \textbf{0.954} & 0.803 & \textbf{0.895}
& 1.5 (Medium)
& 0.751 & \textbf{0.809} & 0.687 & \textbf{0.761} \\

1M
& 0.910 & \textbf{0.940} & 0.786 & \textbf{0.895}
& 2.0 (Easy)
& 0.850 & \textbf{0.894} & 0.794 & \textbf{0.859} \\

\bottomrule
\end{tabular}
}

\end{table}
We compare the average best recall of standalone and paired configurations across varying index sizes to assess the impact of dataset scale on pairing effectiveness in parallel settings under both relaxed and tight constraint profiles (Table~\ref{tab:pairing-size-dimension}). The analysis is restricted to datasets with 1M vectors, with smaller scales (100K, 500K) obtained via subsampling, and focuses on graph-based pairings to isolate effects within a homogeneous family. Across all sizes and RC settings, pairing consistently outperforms standalone configurations. Notably, under the tighter constraint ($p_c = 0.25$), the gains increase with dataset size, indicating greater effectiveness in larger search spaces.
}

\begin{figure}[t]
    \centering
    \includegraphics[width=0.95\linewidth]{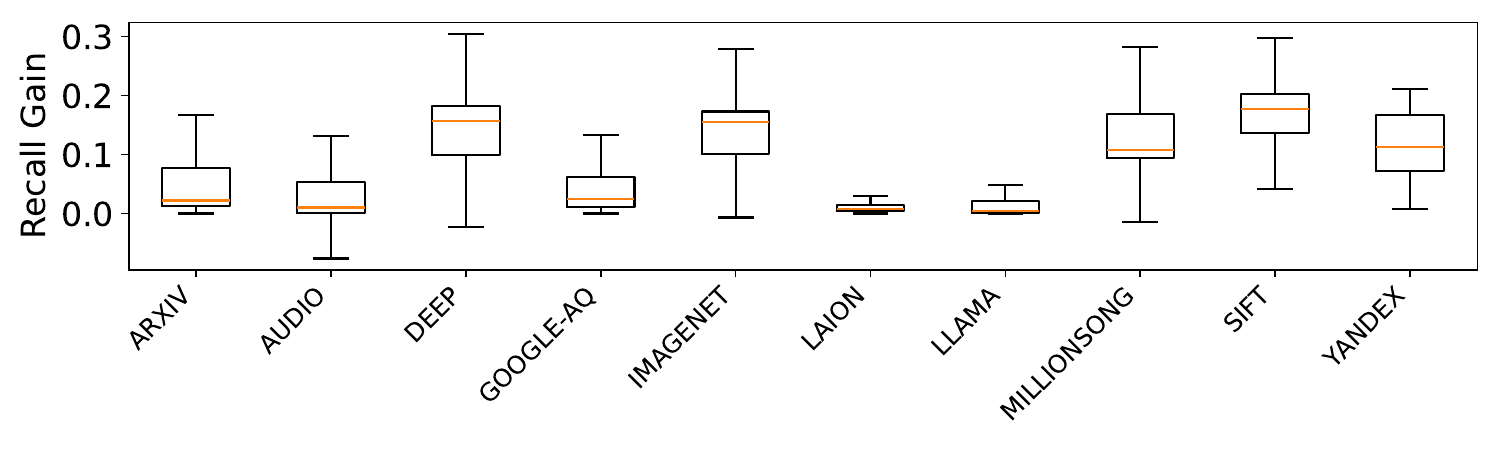}
    \caption{\rev{
    Recall gains of VAQ+HNSW over the better standalone index across configurations on 10 datasets.
    }
    }
    \label{fig:pairing-gain}
\end{figure}

\rev{
\subsubsection{Recall Gain from Pairing.}
\looseness=-1
As shown in Section~\ref{sec:complementary} and Figure~\ref{fig:complmentarity}, VAQ and HNSW exhibit strong complementarity, motivating their pairing. To quantify the recall gains, we evaluate 16 VAQ and 7 HNSW configurations recommended in~\cite{DBLP:journals/pami/MalkovY20,9835314}. For each combination, we compare the paired recall against the higher recall of the two standalone indices. Figure~\ref{fig:pairing-gain} presents the absolute recall gains across 10 datasets, reaching up to $0.20$, with an average per-dataset median gain of $0.08$. These results demonstrate consistent recall improvements from VAQ–HNSW pairing. Next, we evaluate pairings under QPS and construction-cost constraints.
}

\rev{
}

\begin{table*}[t!]
\centering
\caption{\textbf{Recall--QPS Pareto-dominance win rates for untuned index pairings (RQ8).}}
\label{tab:qps_Pareto_dominance_k20}
\resizebox{\textwidth}{!}{%
\sf
\begin{tabular}{|c|c|cc|cc|cc|cc|cc|cc|cc|cc|cc|cc|}
\hline
\multicolumn{2}{|c|}{Pair} & \multicolumn{2}{c|}{ARXIV} & \multicolumn{2}{c|}{AUDIO} & \multicolumn{2}{c|}{DEEP} & \multicolumn{2}{c|}{GOOGLE-AQ} & \multicolumn{2}{c|}{IMAGENET} & \multicolumn{2}{c|}{LAION} & \multicolumn{2}{c|}{LLAMA} & \multicolumn{2}{c|}{MILLIONSONG} & \multicolumn{2}{c|}{SIFT} & \multicolumn{2}{c|}{YANDEX} \\\hline
$L_1$&$L_2$ & $w(L_1)$&$w(L_2)$ & $w(L_1)$&$w(L_2)$ & $w(L_1)$&$w(L_2)$ & $w(L_1)$&$w(L_2)$ & $w(L_1)$&$w(L_2)$ & $w(L_1)$&$w(L_2)$ & $w(L_1)$&$w(L_2)$ & $w(L_1)$&$w(L_2)$ & $w(L_1)$&$w(L_2)$ & $w(L_1)$&$w(L_2)$ \\ \hline
\hline
FLATNAV & HNSW & 0.0\% & 38.4\% & 89.9\% & 93.5\% & 60.9\% & 95.3\% & 7.0\% & 21.0\% & 94.1\% & 92.9\% & 20.8\% & 81.8\% & 51.9\% & 70.1\% & 95.9\% & 95.9\% & 71.8\% & 100.0\% & 0.0\% & 32.5\% \\
NSG & FLATNAV & 28.5\% & 3.9\% & 64.6\% & 92.9\% & 89.3\% & 89.6\% & 39.5\% & 16.2\% & 62.1\% & 100.0\% & 89.8\% & 37.5\% & 48.3\% & 13.1\% & 85.2\% & 100.0\% & 88.0\% & 98.1\% & 50.1\% & 0.0\% \\
NSG & HNSW & 62.5\% & 81.2\% & 74.2\% & 98.4\% & 70.1\% & 97.8\% & 55.4\% & 85.7\% & 78.0\% & 98.6\% & 58.0\% & 83.9\% & 42.9\% & 54.5\% & 83.5\% & 99.5\% & 79.9\% & 100.0\% & 40.2\% & 85.7\% \\
OPQ & IVFPQ & 83.3\% & 0.0\% & 19.4\% & 0.0\% & 36.1\% & 22.2\% & 50.0\% & 0.0\% & 47.2\% & 2.8\% & 50.0\% & 27.8\% & 11.1\% & 0.0\% & 30.6\% & 16.7\% & 50.0\% & 0.0\% & 50.0\% & 50.0\% \\
VAQ & IVFPQ & 38.9\% & 4.2\% & 0.0\% & 52.8\% & 0.0\% & 61.1\% & 38.5\% & 0.0\% & 0.0\% & 55.6\% & 12.8\% & 83.3\% & 10.8\% & 31.9\% & 0.0\% & 52.8\% & 0.0\% & 38.9\% & 41.7\% & 100.0\% \\
VAQ & OPQ & 0.0\% & 83.3\% & 0.0\% & 27.8\% & 0.0\% & 50.0\% & 0.0\% & 50.0\% & 0.0\% & 50.0\% & 0.0\% & 50.0\% & 0.0\% & 16.7\% & 0.0\% & 44.4\% & 0.0\% & 33.3\% & 0.0\% & 50.0\% \\
SCANN & ANNOY & 0.0\% & 88.9\% & 97.8\% & 53.3\% & 35.6\% & 95.6\% & 2.2\% & 97.8\% & 100.0\% & 42.2\% & 0.0\% & 100.0\% & 0.0\% & 91.1\% & 100.0\% & 0.0\% & 77.8\% & 93.3\% & 0.0\% & 100.0\% \\
PM-LSH & DB-LSH & 30.0\% & 0.0\% & 80.9\% & 85.6\% & 81.2\% & 80.6\% & 51.9\% & 1.2\% & 50.0\% & 77.8\% & 68.8\% & 0.0\% & 9.7\% & 0.0\% & 92.5\% & 78.1\% & 91.2\% & 85.7\% & 51.6\% & 0.0\% \\
\hline
\hline
HNSW & VAQ & 3.0\% & 73.2\% & 79.7\% & 26.9\% & 28.7\% & 51.9\% & 1.8\% & 91.1\% & 31.5\% & 36.3\% & 0.0\% & 64.3\% & 0.0\% & 62.5\% & 24.2\% & 83.6\% & 21.7\% & 43.1\% & 0.0\% & 83.3\% \\
FLATNAV & SCANN
& 21.2\% & 7.1\%
& 38.5\% & 0.9\%
& 46.2\% & 4.3\%
& 17.2\% & 14.1\%
& 19.7\% & 0.0\%
& 22.2\% & 35.4\%
& 1.0\% & 0.0\%
& 5.1\% & 0.0\%
& 70.1\% & 1.7\%
& 44.4\% & 5.1\% \\
\hline
\end{tabular}}

\vspace{0.2cm}

\centering
\caption{\textbf{Recall--construction-time Pareto-dominance win rates for untuned index pairings (RQ8).}}
\label{tab:buildtime_Pareto_dominance_k20}
\resizebox{\textwidth}{!}{%
\sf
\begin{tabular}{|c|c|cc|cc|cc|cc|cc|cc|cc|cc|cc|cc|}
\hline
\multicolumn{2}{|c|}{Pair} & \multicolumn{2}{c|}{ARXIV} & \multicolumn{2}{c|}{AUDIO} & \multicolumn{2}{c|}{DEEP} & \multicolumn{2}{c|}{GOOGLE-AQ} & \multicolumn{2}{c|}{IMAGENET} & \multicolumn{2}{c|}{LAION} & \multicolumn{2}{c|}{LLAMA} & \multicolumn{2}{c|}{MILLIONSONG} & \multicolumn{2}{c|}{SIFT} & \multicolumn{2}{c|}{YANDEX} \\\hline
$L_1$&$L_2$ & $w(L_1)$&$w(L_2)$ & $w(L_1)$&$w(L_2)$ & $w(L_1)$&$w(L_2)$ & $w(L_1)$&$w(L_2)$ & $w(L_1)$&$w(L_2)$ & $w(L_1)$&$w(L_2)$ & $w(L_1)$&$w(L_2)$ & $w(L_1)$&$w(L_2)$ & $w(L_1)$&$w(L_2)$ & $w(L_1)$&$w(L_2)$ \\ \hline
\hline
FLATNAV & HNSW & 0.0\% & 16.6\% & 67.5\% & 70.4\% & 45.0\% & 82.2\% & 0.0\% & 16.6\% & 52.7\% & 88.8\% & 7.8\% & 72.7\% & 7.8\% & 77.9\% & 56.8\% & 72.8\% & 10.9\% & 92.3\% & 0.0\% & 16.6\% \\
NSG & FLATNAV & 7.6\% & 0.0\% & 18.1\% & 19.5\% & 53.6\% & 8.8\% & 8.9\% & 0.0\% & 44.8\% & 12.9\% & 36.9\% & 0.0\% & 0.0\% & 0.0\% & 51.1\% & 10.7\% & 18.7\% & 0.0\% & 4.4\% & 0.0\% \\
NSG & HNSW & 30.4\% & 4.5\% & 54.1\% & 3.3\% & 61.0\% & 9.6\% & 31.2\% & 18.8\% & 62.9\% & 23.4\% & 30.4\% & 0.9\% & 0.0\% & 0.0\% & 64.6\% & 3.6\% & 28.6\% & 8.3\% & 28.6\% & 0.0\% \\
OPQ & IVFPQ & 50.0\% & 0.0\% & 2.8\% & 0.0\% & 36.1\% & 25.0\% & 16.7\% & 0.0\% & 47.2\% & 2.8\% & 16.7\% & 0.0\% & 0.0\% & 0.0\% & 11.1\% & 16.7\% & 0.0\% & 8.3\% & 33.3\% & 0.0\% \\
VAQ & IVFPQ & 57.3\% & 15.3\% & 0.0\% & 25.0\% & 0.0\% & 47.2\% & 72.2\% & 16.7\% & 0.0\% & 55.6\% & 33.3\% & 0.0\% & 57.3\% & 0.0\% & 0.0\% & 72.2\% & 0.0\% & 8.3\% & 58.7\% & 0.0\% \\
VAQ & OPQ & 0.0\% & 50.0\% & 0.0\% & 11.1\% & 0.0\% & 50.0\% & 0.3\% & 14.9\% & 0.0\% & 52.8\% & 0.0\% & 12.5\% & 0.0\% & 0.0\% & 0.0\% & 19.4\% & 0.0\% & 27.8\% & 9.0\% & 30.6\% \\
SCANN & ANNOY & 0.0\% & 80.0\% & 100.0\% & 8.9\% & 35.6\% & 95.6\% & 0.0\% & 80.0\% & 100.0\% & 53.3\% & 0.0\% & 80.0\% & 26.7\% & 0.0\% & 100.0\% & 0.0\% & 84.4\% & 46.7\% & 0.0\% & 80.0\% \\
PM-LSH & DB-LSH & 4.1\% & 51.6\% & 86.2\% & 90.0\% & 6.9\% & 77.8\% & 4.1\% & 30.9\% & 40.3\% & 80.3\% & 0.6\% & 42.2\% & 0.0\% & 11.9\% & 85.3\% & 80.6\% & 87.2\% & 90.0\% & 0.0\% & 24.4\% \\
\hline
\hline
HNSW & VAQ & 85.7\% & 20.8\% & 38.3\% & 56.0\% & 84.4\% & 26.3\% & 85.7\% & 45.2\% & 96.0\% & 18.4\% & 0.9\% & 0.0\% & 80.4\% & 38.1\% & 84.4\% & 94.3\% & 85.5\% & 15.0\% & 85.7\% & 17.9\% \\
FLATNAV & SCANN
& 50.5\% & 17.2\%
& 0.0\% & 3.4\%
& 55.6\% & 31.6\%
& 49.5\% & 20.2\%
& 48.7\% & 0.0\%
& 39.4\% & 17.2\%
& 0.0\% & 0.0\%
& 0.0\% & 0.0\%
& 17.1\% & 6.8\%
& 73.7\% & 7.1\% \\
\hline
\end{tabular}}
\end{table*}

\subsection{Index Pairing vs. Index Tuning (RQ8)}
\label{sec:no_tune}
\begin{figure}[t!]
    \centering
\includegraphics[width=0.95\columnwidth]{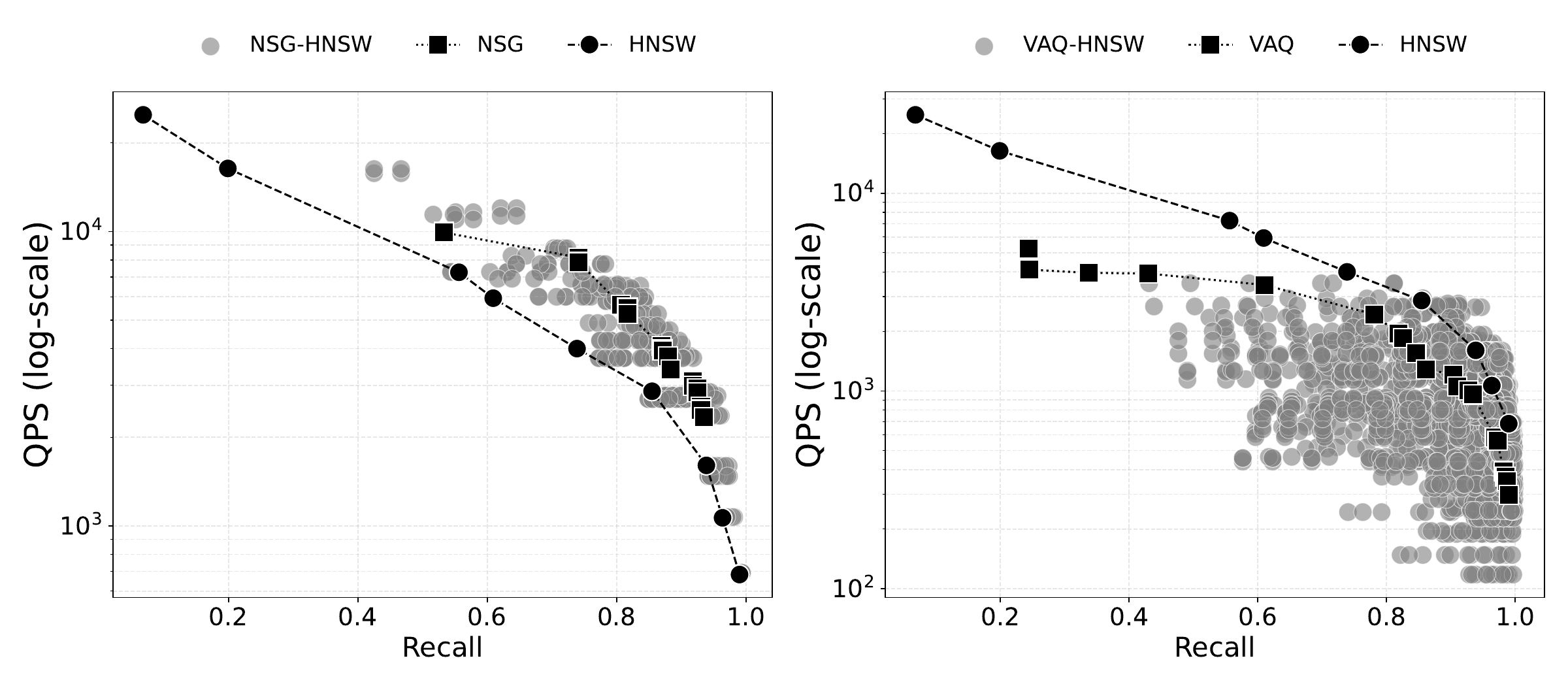}
    \caption{\rev{Pairing configurations of NSG+HNSW and VAQ+HNSW on the DEEP dataset compared to the  recall–QPS Pareto frontiers of standalone ANNS indices.}}
    \label{fig:pair-points}
\end{figure}

\looseness =-1
ANNS performance is highly sensitive to parameter configuration, making optimal tuning challenging and time-consuming. We investigate whether untuned index pairings can outperform Pareto-optimal standalone configurations (RQ8). We compare all pairing configurations against the Pareto frontiers of their constituent indices, considering parallel query processing and index construction.
For each dataset and index pair, we evaluate all combinations of component configurations. For example, 20 PM-LSH and 16 DB-LSH configurations yield 320 pairings. All configurations are adopted from prior studies without dataset-specific tuning.
Figure \ref{fig:pair-points} compares the QPS–Recall performance of paired ANNS indices against the Pareto fronts of their constituent standalone methods. Notably, many pairing configurations outperform the Pareto front of one or both constituent methods, demonstrating the potential benefits of index pairing.
For each pair $(L_1,L_2)$ and dataset, $w(L_i)$ is the percentage of pairing configurations outperforming standalone $L_i$’s Pareto frontier in QPS (Table~\ref{tab:qps_Pareto_dominance_k20}) or construction cost (Table~\ref{tab:buildtime_Pareto_dominance_k20}) at the same recall.

\rev{
\looseness=-1
Graph-based pairings achieve strong performance on the Recall–QPS trade-off. The NSG+HNSW combination is the most consistent, outperforming HNSW on all 10 datasets (54.5\%–100\% win rate) and NSG on 8 datasets.
On the Recall–Construction Time curve, the probability of pairings outperforming their individual components is generally lower. FLATNAV+HNSW is the most effective combination, exceeding HNSW on 7 out of 10 datasets. In contrast, NSG+HNSW provides little improvement on this metric, with win rates against HNSW remaining below 25\% across all datasets, indicating that the construction efficiency of standalone HNSW is not preserved through pairing with NSG.
Quantization-based pairings exhibit limited effectiveness across both metrics, consistent with prior analyses indicating that pairings involving VAQ are less beneficial, as VAQ’s Pareto frontier dominates those of other quantization methods.
Tree-based pairings show dataset-dependent results, with more consistent improvements over ANNOY than over SCANN. 
Hash-based pairings provide meaningful improvements over their individual components across both evaluation metrics, with winning percentages ranging from 52\%–92.5\% for Recall–QPS on most datasets and remaining substantial, though slightly lower, for Recall–Construction Time. Overall, homogeneous pairings
of untuned configurations have a considerable probability of outperforming standalone indices, except in
the 
quantization family. 

We further evaluate heterogeneous pairings using HNSW–VAQ (graph–quantization) and FLATNAV–SCANN (graph–tree). HNSW–VAQ exhibits complementary strengths: Recall–QPS win rates against VAQ range from 52\% to 91\% on most datasets, whereas wins against HNSW rarely exceed 30\%. For Recall–Construction Time, the trend reverses, with wins against HNSW reaching 80\%–96\% on most datasets, while those against VAQ generally remain below 50\%. In contrast, FLATNAV–SCANN exhibits more dataset-dependent gains. Recall–QPS wins against FLATNAV reach 70\% on SIFT but remain below 50\% elsewhere, while wins against SCANN are generally limited. Similarly, construction-time wins against FLATNAV reach 74\% on YANDEX but vary substantially across datasets, with comparatively modest gains against SCANN. These findings demonstrate that heterogeneous pairings can selectively improve different recall–cost trade-offs, although their effectiveness depends strongly on the constituent methods and datasets.
}

\subsection{Storage Overhead of Index Pairing}
\label{sec:same:storage}

\begin{figure}[t!]
    \centering
    \includegraphics[width=0.95\columnwidth]{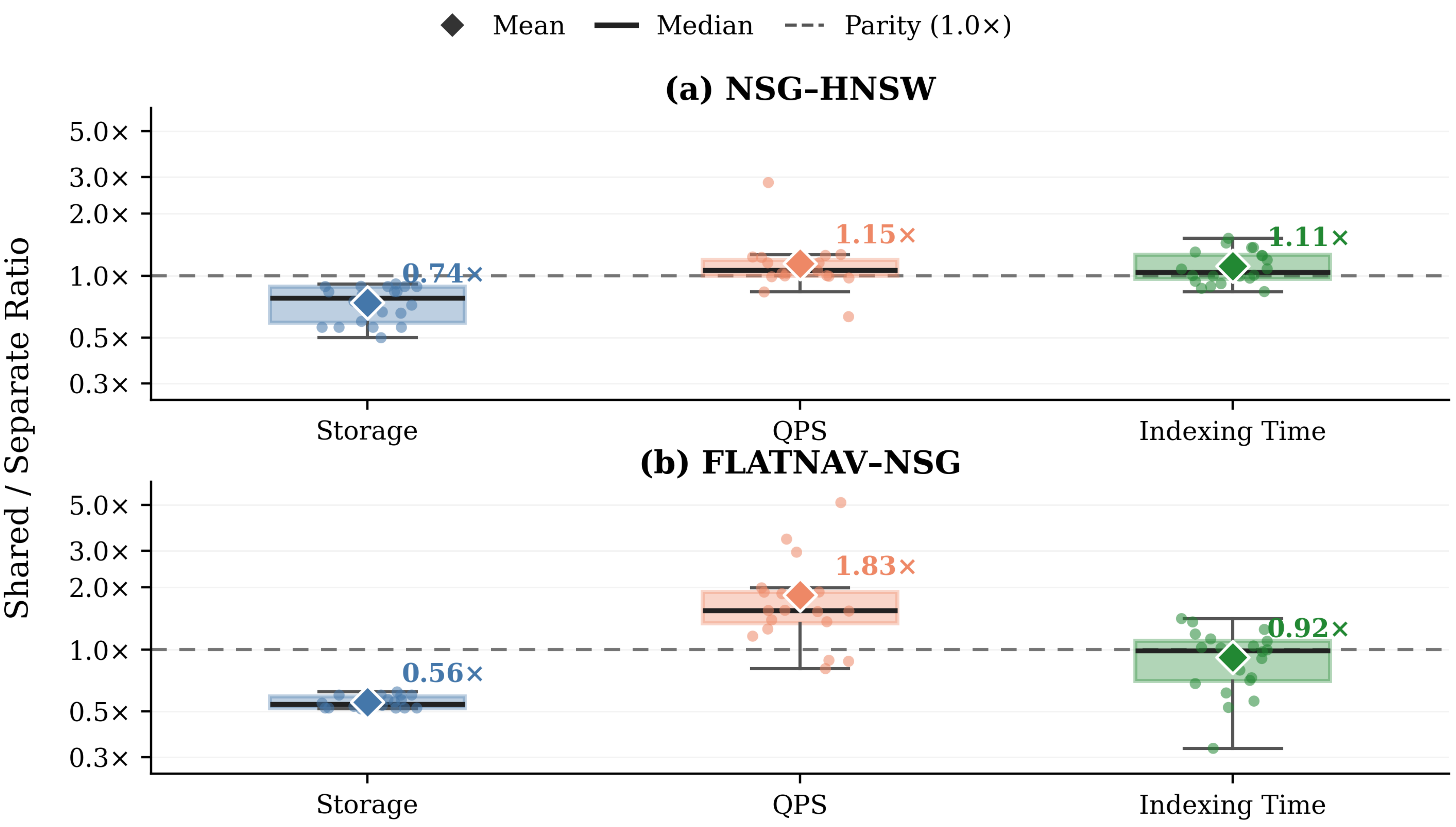}
    \caption{\saminICDE{
    Shared vs. separate vector storage for (a) NSG–HNSW and (b) FLATNAV–NSG across 20 parallel configurations each. Boxplots show storage, QPS, and construction-time ratios (shared/separate).
    }}
    \label{fig:same-storage}
\end{figure}

\saminICDE{
Although PairedANNS combines two indices, they can share a single copy of the underlying vectors while maintaining separate index structures, reducing storage overhead.
To evaluate this optimization, we consider two graph-based pairs, HNSW–NSG and FLATNAV–NSG. HNSW and NSG are both implemented in Faiss, which maintains graph structures separately from vector storage. Thus, both indices can directly share a single storage. In contrast, FLATNAV stores each node’s vector, adjacency list, and label contiguously. We therefore extend FLATNAV with an external-storage mode, where nodes retain only their links and labels while accessing vectors directly from Faiss’s storage buffer, with node identifiers aligned across both implementations.}

\saminICDE{For each dataset, we select the pairing configuration achieving an average recall of $0.95$. We compare two settings: (i) separate storage, where each index independently stores the original vectors, and (ii) shared storage, where both indices reference a single copy of the vectors while retaining their graph structures. Figure~\ref{fig:same-storage} presents the results across both pairs. Shared storage reduces average storage consumption to 0.74$\times$ and 0.56$\times$ that of separate storage for HNSW–NSG and FLATNAV–NSG, respectively, corresponding to reductions of 26\% and 44\%. These results demonstrate consistent storage savings across both pairs, with FLATNAV–NSG benefiting more substantially from eliminating redundant vector storage while preserving independent index structures.}

\saminICDE{We further examine the impact of shared storage on query performance and index construction time. 
As shown in Figure~\ref{fig:same-storage}, shared storage improves QPS by 15\% and 83\% for HNSW–NSG and FLATNAV–NSG, respectively.
Although these improvements vary across configurations, both pairs exhibit substantial gains, with FLATNAV–NSG achieving greater average improvements. 
Meanwhile, shared storage reduces construction time by 8\% for FLATNAV–NSG but increases it by 11\% for HNSW–NSG.
These findings suggest that shared storage can improve query efficiency, while its impact on construction time depends on the paired indices.}

Overall, shared vector storage reduces the memory overhead of parallel index pairing while preserving independent index structures. Across the two evaluated graph-based pairings, it reduces index storage by 26–44\% and improves query throughput by 15–83\%, with pair-dependent construction costs. These findings demonstrate that shared storage improves the memory and query efficiency of parallel index pairing.

\section{Summary of Analysis} \label{sec:summary}

\looseness=-1
Our analysis reveals important insights about the behavior of ANNS indices and pairings thereof.
First, \rev{we confirmed previous studies, showing that no algorithm consistently outperforms all others across different datasets and under different requirements in query throughput and construction cost (RQ1).} 
Second, the ANN sets computed by different methods do not have significant overlap, rendering them complementary (RQ2).
Third, 
for a given ANNS method to be effective, tedious
parameter tuning needs to be performed each time the method is applied to a different dataset (RQ3).
Fourth, 
our Pareto-based domination analysis reveals that several method pairs in the same category or different ones have complementary strengths
with respect to query latency and construction cost (RQ4).

\saminICDE{
Index pairing exhibits substantial variability across algorithm families, datasets, and constraints (RQ5–RQ8). 
Graph-based pairings consistently improve Recall–QPS, frequently outperforming standalone methods. 
Quantization-based pairings offer limited QPS benefits but can improve construction time. Hash- and tree-based pairings show dataset-dependent gains in QPS and construction time, while heterogeneous pairings yield mixed results. 
Notably, pairing yields greater gains on harder queries, OOD datasets, and larger datasets.
}

\saminICDE{Finally, shared vector storage substantially reduces pairing overhead (RQ9). For HNSW–NSG and FLATNAV–NSG, shared storage reduces memory consumption by 26\% and 44\%, while improving QPS by 15\% and 83\%, respectively. Construction time increases by 11\% for HNSW–NSG but decreases by 8\% for FLATNAV–NSG, demonstrating that shared storage improves memory and query efficiency with pair-dependent construction costs.}

\rev{Overall, our analysis demonstrates that pairing consistently improves recall across a wide range of settings, with the gains generally increasing with query difficulty, distribution shift, and data scale.}
Pairing effectiveness depends strongly on the method family, dataset properties, and whether the system is throughput or build-time limited. Still, given that ad hoc pairings often outperform their optimized standalone components (RQ8), the idea of ANNS index pairing is well worth studying in more depth in the future.

\section{Pairing Guideline}\label{sec:guideline}

\begin{figure}[t]
    \centering
    \includegraphics[width=0.99\linewidth]{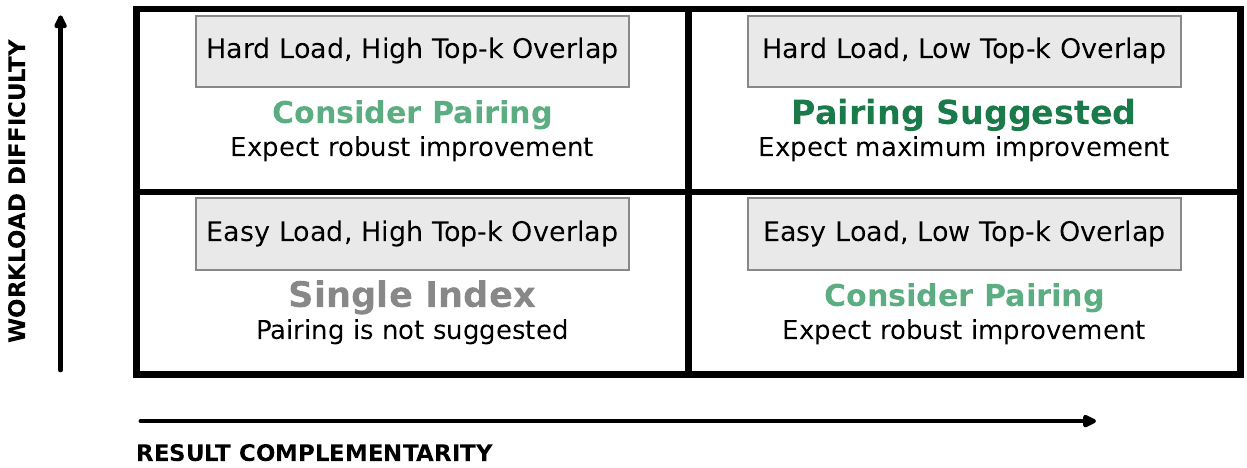}
    \caption{Pairing decision guideline based on workload difficulty and result complementarity, assuming parallel execution and no strict dominance by either index.
    } \label{fig:guideline}
\end{figure}

ANNS index pairing is effective under specific conditions. First, systems should ideally run both indices in parallel; if indices must execute sequentially, the overall performance benefits become highly variable and uncertain. Query and construction time between the constituent methods should be reasonably comparable, since the slower method sets a floor on parallel-execution latency. Furthermore, a pairing is effective when the constituent indices exhibit complementary query-latency and construction-cost trade-offs. For instance, pairing is justified when one method performs better in construction time while the other achieves faster search. If one index strictly dominates both performance metrics (as observed within the quantization family, where VAQ dominates OPQ, IVFPQ, and PQ), the pairing should be skipped. Also, the success of pairing relies on the complementarity of the retrieved candidate sets; because different algorithms inherently recover distinct subsets of the true nearest neighbors, often sharing only 41\% to 73\% of their results, merging them provides far more comprehensive neighborhood coverage than any single index alone. Finally, the magnitude of the performance gain depends on the target workload. Pairing is highly beneficial when handling OOD datasets, hard queries, large datasets, or tight latency budgets, with gains growing alongside problem difficulty. Figure~\ref{fig:guideline} summarizes this decision process as a function of workload difficulty and result complementarity.

When selecting specific components, different algorithmic families exhibit distinct behaviors. Among homogeneous pairings, graph-based combinations perform most consistently across datasets: combining NSG and HNSW maximizes query throughput, whereas pairing FLATNAV and HNSW minimizes index construction time. Conversely, homogeneous quantization pairings are rarely beneficial, as highly optimized methods like VAQ establish a dominant Pareto frontier that leaves little room for complementary improvements. 
While hash-based and tree-based pairings can deliver substantial efficiency improvements, 
their gains are less consistent and more dataset-dependent than those of graph-based pairings.
Lastly, heterogeneous pairings exhibit varying degrees of complementarity. HNSW+VAQ leverages the fast search of graph-based indexing and the low construction cost of quantization, whereas SCANN+FLATNAV exploits distinct partition-based and graph-based search strategies to improve recall, despite FLATNAV’s dominance in query and construction efficiency.

\section{Directions for Future Work} \label{sec:future-work}

\saminICDE{Beyond demonstrating the effectiveness of ANNS pairing, our study highlights several promising research directions.}

\stitle{Theoretical Analysis of Complementarity.}
Our empirical findings identify effective pairings, but the factors driving complementarity remain unclear. Future theoretical work could examine how index characteristics and data distributions influence complementary strengths across the search space. Understanding structural properties, such as graph connectivity, quantization errors, and hash collision rates, could guide adaptive pairing strategies based on query characteristics and search-space regions.

\stitle{Learned Models for Pairing Selection.}
Optimal index pairing is highly context-dependent, varying with dataset characteristics, query workload, and performance requirements. 
Future work should develop learned models that automatically predict the most effective pair configuration for 
a particular use case.
Such models could leverage features extracted from the data distribution (intrinsic dimensionality, local clustering structure, NN distance distributions) and query workload patterns to forecast which pair combinations will achieve superior recall-latency trade-offs.

\stitle{ANNS Index Ensembles.} 
While this work demonstrates the benefits of pairing two indices, a natural extension is to explore ensembles of more than two. 
Multi-index ensembles may leverage broader forms of complementarity and achieve superior recall-latency trade-offs compared to pairwise combinations.
On the other hand, combining more than two indices increases the resource requirements (e.g., memory) and potentially the construction and search latencies.
Hence, future work should also address the following RQ: What is the optimal ensemble size before performance gains level off? 

\rev{
\stitle{Cross-Embedding Pairing.} Our study pairs indices within a single embedding space. A natural extension is pairing indices across embeddings generated by different encoders for the same objects, exploiting semantic complementarity between embedding spaces.
}

\section{Conclusion} \label{sec:conclusion}
In this paper, we investigate the performance of ANNS methods from a new perspective, shifting the focus from competition to collaboration. Rather than identifying a single superior method, we explore the complementary strengths of different ANNS algorithms and their potential to improve search performance through index pairing. Specifically, we examine how combining search results from two distinct ANNS indices can leverage their complementary capabilities to achieve more robust and efficient similarity search.
\rev{Our experimental results on \rev{20} real-world datasets confirm that no single ANNS method outperforms all others across the spectrum of performance requirements and constraints related to accuracy, query latency, and construction cost.}
We also showed that there is a clear potential for merging ANNS results from different methods. 

We then evaluated the effectiveness of pairing methods within the same category (e.g., graph–graph) and across different categories (e.g., graph–quantization or graph–tree), demonstrating that index pairings frequently outperform individually tuned indices.
\rev{Importantly, pairing yields greater benefits for harder queries, larger datasets, and under stronger distribution shifts.}
Furthermore, we demonstrated that, unlike individual methods, the performance of pairings is less sensitive to tuning. 
\saminICDE{Our storage analysis further demonstrates that shared vector storage reduces memory requirements by 26–44\% and improves QPS by 15–83\%, while reducing construction time by 8\% for FLATNAV–NSG with only an 11\% increase for HNSW–NSG.}
Finally, based on our analysis, we provide practical guidelines for selecting candidate pairs across different scenarios.
\saminICDE{Our findings motivate further research into combining ANNS methods to develop robust ANN frameworks.}

\bibliographystyle{IEEEtran}
\bibliography{sample-base}

\end{document}